\UseRawInputEncoding
\documentclass[% 
reprint,
nofootinbib,
 amsmath,amssymb,
 aps,
]{revtex4-2}

\usepackage{graphicx}% Include figure files
\usepackage{dcolumn}% Align table columns on decimal point
\usepackage{bm}% bold math
\usepackage{amsmath}
\usepackage{xcolor}
\usepackage{siunitx}

\begin{document}

\newcommand{\fjr}[1]{{\color{teal} \textbf{FR: } #1}}
\newcommand{\hlm}[1]{{\color{red} \textbf{HLM: } #1}}
\newcommand{\se}[1]{{\color{blue} \textbf{SE: } #1}}

\newcommand{\Hbar}{\overline{\text{H}}}

\preprint{APS/123-QED}

\title{Relativistic Corrections to the Diamagnetic Shift in Hydrogen and Antihydrogen 1S and 2S States}

\author{H. L. McKague}
    \email{hmckague@purdue.edu}
\affiliation{Department of Physics and Astronomy, Purdue University, West Lafayette, Indiana 47906 USA}
 
\author{S. Eriksson}
    \email{s.j.eriksson@swansea.ac.uk}
\affiliation{Department of Physics, Swansea University, Swansea SA2 8PP, U.K.}
    
\author{F. Robicheaux}
    \email{robichf@purdue.edu}
\affiliation{Department of Physics and Astronomy, Purdue University, West Lafayette, Indiana 47906 USA}
 
\author{G. M. Shore}
    \email{g.m.shore@swansea.ac.uk}
\affiliation{Department of Physics, Swansea University, Swansea SA2 8PP, U.K.}

\date{\today}% It is always \today, today,

\begin{abstract}

Precision measurements of the $1S$--$2S$ energy interval in antihydrogen can now routinely be performed 
in the ALPHA experiment at CERN, yielding stringent tests of charge-parity-time invariance when 
compared with the corresponding interval in hydrogen. The antihydrogen experiment is currently 
constrained to operations at  $B\sim$  \qty{1}{\tesla} and therefore, to conduct the comparison, 
the previously obtained zero-field result in hydrogen must be adjusted by energy shifts arising 
from the magnetic field. We consider the diamagnetic effect in the hydrogen atom and find a 
hitherto unaccounted for relativistic correction of  \qty{-14.4}{\hertz} ($B$/\unit{\tesla})$^2$  
to the $1S$--$2S$ transition energy. The correction is commensurate with the uncertainty of the 
hydrogen experiment and will be of importance in endeavours to improve the charge-parity-time 
invariance test. We present a comprehensive treatment to provide further context, showing the 
energy hierarchy of corrections, and allowing an extension to highly charged hydrogen-like ions 
with excellent agreement with recently published numerical work.

%
% , independent 
%of nuclear charge. \hlm{test} \fjr{test} \se{test} 
\end{abstract}

\maketitle

%\tableofcontents

\section{\label{sec: intro} Introduction}

The difference between bound-state energy intervals in matter and antimatter species can straightforwardly 
be interpreted as a stringent test of charge conjugation, parity inversion and time reversal 
(charge-parity-time, CPT) invariance~\cite{Charlton2022}. A direct comparison requires that the 
experiments with matter and antimatter are conducted in identical conditions. Alternatively, 
if the conditions differ, all systematic shifts of the bound-state energy must be evaluated 
with an accuracy commensurate with the experimental uncertainty. The hydrogen-antihydrogen 
system is attractive from this perspective due to the narrow natural linewidth of the 
$1S$--$2S$ transition which in combination with frequency measurements leads to a high precision, 
and the theoretical tractability of atomic hydrogen which allows a detailed understanding of the 
energy spectrum. Furthermore, both hydrogen and antihydrogen are experimentally available, 
albeit not yet in the same apparatus. To achieve experimentally significant sample sizes, 
antihydrogen must first be synthesised from the constituent antiprotons and positrons in a 
Penning-Malmberg trap, and to achieve sufficient interaction time for laser spectroscopy, 
the anti-atoms must be confined in a magnetic-minimum trap to avoid annihilation~\cite{Andresen2010}. 
The most efficient synthesis and trapping imposes a central magnetic field of $B\sim$ \qty{1}{\tesla} 
during $1S$--$2S$ two-photon spectroscopy of antihydrogen~\cite{Ahmadi2017}. 
In contrast, the corresponding spectroscopy of atomic hydrogen takes place in a beam near 
zero field~\cite{PhysRevLett.107.203001}.  A CPT-comparison requires reconciling these 
differing experimental conditions by adjusting the hydrogen result to the central $B$-field 
of the ALPHA apparatus with a calculation of field-dependent frequency shifts on the trappable 
hyperfine states including the diamagnetic effect~\cite{Rasmussen_2017}.

The CPT-test is currently limited by the uncertainty in the antihydrogen $1S$--$2S$ interval 
of $\sim$\qty{5}{\kilo\hertz}~\cite{Ahmadi2018characterization,Baker2025}, which yields a 
precision of \num{2e-12} relative to the transition frequency. Recent efforts in the ALPHA 
experiment at CERN have addressed the two most significant sources of uncertainty arising 
from statistics and frequency metrology by accumulating significantly larger samples~\cite{Akbari2025} 
while reducing the transit-time linewidth via laser and adiabatic 
cooling~\cite{Baker2021lasercooling,Ahmadi2024} and the introduction of primary frequency 
reference~\cite{Nauta2025}. It can be anticipated that future measurements of the $1S$--$2S$ interval 
will benefit from these advances and it is therefore prudent to review the frequency shift from 
the $B$-field including corrections at the level of the uncertainty in the hydrogen experiment 
of \qty{10}{\hertz}~\cite{PhysRevLett.107.203001}.

Here, we present a comprehensive treatment of relativistic corrections
to the diamagnetic shift from Dirac theory, corresponding to the tree level of QED.
While the background theory is well known, the
application to hydrogen-antihydrogen energy intervals at
$B\sim$\qty{1}{\tesla} with sufficient accuracy will be of crucial
importance when interpreting future experimental
results as tests of CPT-invariance. We therefore retain sufficient
detail such that effects at the relevant precision can be
identified in a readily available collection specific to this
application.  We approach the problem by perturbation theory using the
leading order terms in the Breit Hamiltonian with Schr{\"o}dinger
wavefunctions and the Dirac Hamiltonian directly with spinor
wavefunctions. Naturally, both approaches agree, but the advantage of
the former is, as usual, an intuitive understanding of the origin of
the effects and a simple energy hierarchy of the corrections. We
extend the formalism to highly charged ions with atom numbers $Z>1$
and find excellent agreement between our analytical approach and
recent numerical work~\cite{russians} at the tree level. We conduct
second-order perturbation theory calculations both numerically and
using the Dalgarno-Lewis method with outcomes in agreement. The latter
allows a fully analytical solution in the relativistic expansion in both the Schr{\"o}dinger and
Dirac wavefunction bases. The significant outcome for hydrogen-antihydrogen CPT-comparisons 
is a  \qty{-14.4}{\hertz} ($B$/\unit{\tesla})$^2$ correction to the $1S$--$2S$ interval which 
arises from the product of the kinetic and Darwin terms in the Breit Hamiltonian with the 
diamagnetic term. The correction includes a common shift to both the $1S$ and $2S$ states 
at $O(B^2)$ from the quadratic Zeeman term. We show that higher order corrections at the 
tree level will not limit the comparison at current experimental uncertainty in hydrogen, 
but will become important if the precision improves beyond that. QED corrections to the 
diamagnetic effect from 1-loop vacuum and self-energy effects remain insignificant below 
the \qty{1}{\hertz} level under the assumption that they are suppressed by the fine structure constant.

This paper is organised as follows: We begin by reviewing the diamagnetic effect 
in section~\ref{sec: diamagnetic effect}. Section~\ref{newsec 3} presents second-order perturbation
theory with Schr{\"o}dinger wavefunctions with results relevant to the $1S$--$2S$ interval presented 
in section~\ref{sec: numerical}. Section~\ref{sec: Dirac} presents a complementary treatment 
in the Dirac 4-spinor formalism.
In section~\ref{sec: z} we extend the treatment to $Z>1$ and compare our results with previously 
published numerical results for $Z=14-92$.  
We conclude with a summary in section~\ref{sec: conclusions}. There are two Appendices, in which we present 
the analytic solution of the Dalgarno-Lewis equations in the Dirac spinor formlism in the relativistic 
expansion and the full numerical results for the diamagnetic shift in charged hydrogen-like ions.

\section{\label{sec: diamagnetic effect}The Diamagnetic Effect}

In this section we review the theoretical basis of the calculation of the diamagnetic effect
in hydrogen in order to give a fully systematic treatment of the recoil corrections, of $O(m_e/m_p)$,
and the leading relativistic effects, of $O(\alpha^2)$. These are now for the first time becoming experimentally
relevant given the improving accuracy of hydrogen and antihydrogen spectroscopy in the large
magnetic field environment of Penning traps.

\subsection{\label{sec: Graham Non-Rel} Non-relativistic theory and Recoil effects}

The analysis of recoil effects on the diamagnetic shift requires a careful formulation of
the classical dynamics of the bound-state system, in particular the proper choice of 
centre of momentum (CM) variables in the presence of a strong background magnetic field
\cite{Johnson,schmelcher}.

The effect of a magnetic field on the spectrum of the hydrogen atom is found
by making the minimal substitution $\vec{p} \rightarrow \vec{p} - q \vec{A}$ in the Hamiltonian
where, for a constant magnetic field, the potential is $\vec{A} = \frac{1}{2}  \vec{B}\times \vec{r}$.
Neglecting spin interactions here, the Hamiltonian is then
\begin{equation}
    H_0 = \frac{1}{2m_e} \big(\vec{p}_e + \frac{e}{2} \vec{B}\times \vec{r}_e\big)^2 
    + \frac{1}{2m_p} \big(\vec{p}_p - \frac{e}{2} \vec{B}\times \vec{r}_p\big)^2  + V(|\vec{r}_e - \vec{r}_p|) \ ,
    \label{G1}
\end{equation}
where $e$, $p$ denote the electron and proton respectively and 
$V = - \alpha / |\vec{r}_e - \vec{r}_p|$ is the Coulomb potential.

Transforming CM coordinates $\vec{r} = \vec{r}_e - \vec{r}_p$,
$\vec{R} = \tfrac{1}{M}(m_e \vec{r}_e + m_p \vec{r}_p)$ with $M = m_e + m_p$ and defining the corresponding
conjugate momenta $\vec{p} = \tfrac{1}{M}(m_p \vec{p}_e - m_e \vec{p}_p)$, $\vec{P} = \vec{p}_e + \vec{p}_p$,
the Hamiltonian may be re-expressed as
\begin{equation}
    H_0 = \frac{1}{2\mu} \big( \vec{p} + \frac{e}{2}  \vec{B} \times (\lambda \vec{r} + \vec{R})\big)^2
    + \frac{1}{2M}\big(\vec{P} + \frac{e}{2}  \vec{B}\times \vec{r}\big)^2 + V(r) \ .
    \label{G2}
\end{equation}
Here, $\mu = m_e m_p/M$ is the reduced mass and the parameter $\lambda = (m_p - m_e)/M \simeq
1 - 2 m_e/m_p$.

This is, however, not yet in the required form for two related reasons.
First, in a constant background field the energy levels should be invariant under changes in
the CM position $\vec{R}$ of the atom, so this should not appear explicitly in the Hamiltonian. 
Second, the momentum $\vec{P}$ is not conserved, whereas the symmetry under shifts in $\vec{R}$
implies the existence of a conserved CM momentum.
These issues are resolved by making a canonical change of momentum variables from
$(\vec{p},\,\vec{P})$ to $(\vec{k},\,\vec{K})$ with
\begin{equation}
    \vec{k} = \vec{p} + \frac{e}{2}  \vec{B} \times \vec{R}\ , ~~~~~~~~
    \vec{K} = \vec{P} - \frac{e}{2}  \vec{B} \times \vec{r} \ .
    \label{G3}
\end{equation}
This removes the explicit dependence on $\vec{R}$ in the Hamiltonian (\ref{G2}), while using the
equations of motion $\dot{\vec{r}} = \nabla_{\vec{p}} H$ and $\dot{\vec{P}} = - \nabla_{\vec{R}} H$
shows that $\vec{K}$ is conserved and is therefore the correct momentum to describe the CM motion
of the atom \cite{Johnson,schmelcher}.

As a canonical transformation, this ensures that the commutators $[r_i,k_j] = [R_i,K_j] = i\delta_{ij}$,
while $[K_i, k_j] = 0$. In turn, this means that in these variables the 
Schr\"odinger equation separates as usual into an equation describing the atom CM motion 
and an effective single-body equation for the electron with momentum $\vec{k}$ and reduced mass $\mu$.

The Hamiltonian in the new variables is 
\begin{equation}
    H_0 = \frac{1}{2\mu} \big( \vec{k} + \frac{1}{2} \lambda e \vec{B} \times \vec{r}\big)^2 
    ~+~ \frac{1}{2M} \big(\vec{K} + e \vec{B} \times \vec{r}\big)^2 ~+~ V(r)\ .
    \label{G4}
\end{equation}
To interpret this physically, we expand out and collect terms in the form 
\begin{equation}
    H_0 = \frac{1}{2\mu} k^2 + g_L \mu_B \vec{B}\cdot \vec{L} + \frac{e^2}{8\mu} (\vec{B}\times\vec{r})^2
    + \frac{1}{2 M}K^2 + e \vec{r}\cdot\vec{E} + V(r)\ .
    \label{G5}
\end{equation}
where $\vec{L} = \vec{r} \times \vec{k}$ is the electron orbital angular momentum
and $\vec{E} = \tfrac{1}{M} \vec{K} \times \vec{B}$.

The diamagnetic term is
\begin{equation}
    H_\text{dia} ~=~ \frac{e^2}{8\mu} (\vec{B}\times\vec{r})^2 ~~=~
    \frac{e^2 B^2}{8\mu} (x^2 + y^2) \ ,
    \label{G6}
\end{equation}
for a $\vec{B}$ field aligned in the $z$-direction.
Evaluating its expectation value in a general state $|L\,M\rangle$
gives
%\begin{equation}
%    H_\text{dia} = \frac{e^2 B^2}{8\mu}  \frac{2}{3} r^2 \Big(1 - \sqrt{\tfrac{4\pi}{5}} Y_{20} \Big)\ .
%    \label{G7}
%\end{equation}
\begin{equation}
    \langle L\,M|H_\text{dia}|L\,M\rangle = \frac{e^2 B^2}{8\mu} \frac{2}{3} \langle r^2\rangle
    \Big(1 - \frac{L(L+1) - 3 M^2}{(2L-1)(2L+3)} \Big) \ ,
    \label{G8}
\end{equation}
so the evaluation in the $1S$ and $2S$ states of interest here reduces to finding $\langle r^2\rangle$. 
Note that $H_\text{dia}$ also has non-vanishing matrix elements between states with $|\Delta L|= 0,2$.

The key point here is how the proton recoil effects of $O(m_e/m_p)$ conspire to give precisely
the reduced mass $\mu$ in $H_\text{dia}$, arising from the sum $(\lambda^2 + 4\mu/M) = 1$ in (\ref{G4}).
Crucially, note that this result is not correctly recovered by reading off the coefficient 
of $O(\vec{B}\times\vec{r})^2$ immediately in (\ref{G2}), before the transformation to momenta 
$(\vec{k},\,\vec{K})$.

This natural-looking, but non-trivial, result can be contrasted with the recoil effect in the 
orbital Zeeman term, where $g_L = \lambda m_e/\mu = 1 - m_e/m_p$ and does not 
follow the simple substitution of $m_e$ by $\mu$.  

The remaining interaction in (\ref{G5}) is a motional dc Stark effect due to a dipole interaction with 
the induced electric field $\vec{E}$ due to the motion of the atom in
the background magnetic field.
The separation of the Schr\"odinger equation in the variables $\vec{k}$, $\vec{K}$ allows its expectation 
value to be evaluated as
\begin{equation}
\Delta E_\text{Stark} = \frac{e}{M}\, \langle \vec{r}\,\rangle \cdot(\langle \vec{K}\,\rangle
\times \vec{B}) \ .
\label{G9}
\end{equation}
This is a significant correction at the levels of precision considered here and is discussed in more 
detail in \cite{Rasmussen_2017}.

The diamagnetic corrections to the energies of the $1S$ and $2S$ states of 
hydrogen in the magnetic field characteristic of the ALPHA trap
are now readily calculated:\footnote{Throughout this paper we use natural units $\hbar = c = 1$.
The conventional Bohr radius is $a_0 = 1/(\alpha m_e)$, with $\alpha$ the fine structure 
constant, and the Bohr magneton $\mu_B = e/(2 m_e)$. The magnetic field combination $e B/(2 m_e^2) = 1.132758 \times 10^{-10}(B/1\text{T})$ 
is dimensionless.
Energies are expressed in units of 
$h \text{Hz}$, but for simplicity of notation we omit the $h$ factor which is understood in the 
above expressions..}  
\begin{equation}
\begin{split}
    E_{\text{dia},1S}^{(0)}  ~=~ \frac{e^2B^2}{4\, \mu}\, a_{0,\mu}^2 ~&=~ 
    \frac{1}{\alpha^2}\frac{e^2 B^2}{4\mu^3} \\
    & =\; 29,821.4 \text{ Hz ($B$/1T)}^2 \ ,
\end{split}
    \label{G10}
\end{equation}
\begin{equation}
\begin{split}
    E_{\text{dia},2S}^{(0)} = 14\, \frac{e^2B^2}{4\,\mu}\, a_{0,\mu}^2 ~&=~
    14\, \frac{1}{\alpha^2}\frac{e^2 B^2}{4\mu^3} \\
    &= \; 417,499.0 \text{ Hz ($B$/1T)}^2 \ ,
\end{split}
    \label{G11}
\end{equation} 
where $a_{0,\mu} = 1/(\alpha \mu)$ is the Bohr radius calculated using the reduced mass. The transition frequency is therefore
shifted by
\begin{equation}
    \Delta E_\text{dia}^{(0)} = 387,677.6 \text{ Hz ($B$/1T)}^2\,.
    \label{G12}
\end{equation} 

\subsection{\label{sec: Graham Rel} Relativistic corrections}

The Dirac Hamiltonian for an electron of charge $-e$ in a background electromagnetic field
$(A_0, \vec{A})$ follows immediately from the Dirac equation itself and is
\begin{equation}
H = \beta m + e A_0 + \vec{\alpha}\cdot(\vec{p} + e \vec{A}) \ .
\label{GD1}
\end{equation}
Using the explicit forms of the Dirac matrices $(\beta,\vec{\alpha})$, the Hamiltonian takes
the following block matrix form acting on the 4-component spinor wave function,
\begin{equation}
H = \begin{pmatrix} m + e A_0 &~~ \vec{\sigma}\cdot(\vec{p} + e \vec{A}\,) \\[4pt]
\vec{\sigma}\cdot(\vec{p} + e \vec{A}\,) &~~ -m + e A_0 \end{pmatrix}
\label{GD2}
\end{equation}
where $\vec{\sigma}$ are the Pauli matrices and we identify $\vec{S} = \frac{1}{2}\vec{\sigma}$.
The eigenvalues of this matrix, suitably expanded, give the relativistic corrections to the
Hamiltonian acting on the spin-dependent two-component particle and antiparticle
states.

In leading order, identifying the Coulomb potential $V = e A_0$ and with 
$\vec{A} = \frac{1}{2} \vec{B}\times\vec{r}$, the Hamiltonian is
\begin{align}
H_0 &= m + e A_0 + \frac{1}{2m} \big(\vec{\sigma}\cdot(\vec{p} + e \vec{A}\,))^2 \nonumber \\
&= m + V + \frac{1}{2m} \Big(p^2 + \frac{e^2}{4} (\vec{B}\times\vec{r})^2 
+ e \vec{B}\cdot(\vec{L} + 2\vec{S}) \Big)\ .
\label{GD3}
\end{align}

Higher-order terms are developed iteratively, taking careful account of the 
non-trivial commutation relations of the momentum with $V$ and $e\vec{A}$. 
These give rise to the familiar spin-orbit and Darwin interactions, together with a 
less-familiar tensor Zeeman interaction.

For our purposes, the leading relativistic corrections are encoded in the Breit Hamiltonian
\cite{BetheSalpeter,PachuckiBreit}. 
This is found by expanding the Dirac Hamiltonian for the electron and proton separately 
as described above, 
augmented by a single-photon exchange interaction. It can be written as a sum of terms each 
with a clear physical interpretation. In this section, we assemble these terms and investigate
how they contribute to the diamagnetic shift.

Introducing the background field as above through minimal
substitution on the elementary particle momenta, with notation
$\vec{\pi}_e = \vec{p}_e + \frac{e}{2} \vec{B} \times \vec{r}_e$ and
$\vec{\pi}_p = \vec{p}_p - \frac{e}{2} \vec{B} \times \vec{r}_p$,
the Breit Hamiltonian becomes
\begin{equation}
    H = H_0 + H_\text{kin} + H_\text{D} + H_\text{SO} + H_\text{OO} + H_\text{SS} \ ,
    \label{GR1}
\end{equation}
where $H_0$ is given in (\ref{G1}) together with the spin Zeeman terms,
\begin{equation}
    H_{0,spin} =  g_e \mu_B \vec{B}\cdot\vec{S} - g_p \frac{m_e}{m_p} \mu_B \vec{B}\cdot \vec{I} \ ,
    \label{GR2}
\end{equation}
with (\ref{GD3}) clearly showing the Dirac prediction $g_e = 2$. 

The relativistic correction to the kinetic energy gives
\begin{equation}
    H_\text{kin} = - \frac{1}{8 m_e^3} (\vec{\sigma_e}\cdot\vec{\pi_e})^4 
    - \frac{1}{8 m_p^3} (\vec{\sigma_p}\cdot\vec{\pi_p})^4 \ ,
    \label{GR3}
\end{equation}
while the Darwin term, which has non-vanishing expectation values only in $S$-states, is
\begin{equation}
    H_\text{D} = \frac{1}{8}\alpha \Big(\frac{1}{m_e^2} + \frac{1}{m_p^2}\Big) 4\pi \delta^3(\vec{r}) \ ,
    \label{GR4}
\end{equation}
in each case simply adding the electron and proton effects separately.

The spin-orbit term is
\begin{align}
    H_\text{SO} = &\frac{\alpha}{2 r^3}\Big( \frac{1}{m_e^2}(\vec{r}\times\vec{\pi}_e)\cdot \vec{S}  
    - \frac{1}{m_p^2} (\vec{r} \times \vec{\pi}_p)\cdot \vec{I} \nonumber \\
    &- \frac{2}{m_e m_p}(\vec{r}\times\vec{\pi}_p)\cdot \vec{S} +
    \frac{2}{m_e m_p}(\vec{r}\times\vec{\pi}_e)\cdot{I} \Big) \ .
    \label{GR5}
\end{align}
Here, the first two terms can be found from the single-particle Dirac equations, whereas
the second two, like $H_\text{OO}$ and $H_\text{SS}$, are genuine interaction terms found 
from the single-photon exchange Feynman diagram with the photon propagator in Coulomb gauge
coupling to the electron and proton electromagnetic currents.

The orbit-orbit Hamiltonian is
\begin{equation}
    H_\text{OO} = \frac{\alpha}{2 m_e m_p} \Big[ \frac{1}{r} \vec{\pi}_e \cdot \vec{\pi}_p 
    + \frac{1}{r^3} (\vec{\pi}_e\cdot\vec{r}) (\vec{r}\cdot\vec{\pi}_p) \Big]_\text{sym} \ ,
    \label{GR6}
\end{equation}
where the $[\ldots]_\text{sym}$ notation is an instruction to order the operators so that 
the expression in $[\ldots]$ is Hermitian. 
This is the extension of the instantaneous Coulomb interaction in $H_0$ required for 
consistency with special relativity. 

Finally, the spin-spin interaction is 
\begin{equation}
    H_\text{SS} = \frac{2}{3} \frac{\alpha}{m_e m_p} \vec{I}\cdot \vec{S}\, 4 \pi \delta^3(\vec{r}) 
    - \frac{\alpha}{m_e m_p} \Big(\frac{1}{r^3}\vec{I}\cdot\vec{S} 
    - \frac{3}{r^5} \vec{S}\cdot \vec{r}\,\, \vec{I}\cdot\vec{r} \Big) \ .
    \label{GR7}
\end{equation}
The first term is the standard hyperfine interaction, while the second is a magnetic dipole-dipole
interaction.

To use this Hamiltonian to describe the internal structure of the atom, separated from its CM motion, 
we must at this point re-express $H$ in terms of the canonical momenta $\vec{k}$ and $\vec{K}$
introduced in (\ref{G3}). Making the transformation directly from $p_e$, $p_p$ gives
\begin{align}
    \vec{\pi}_e &= \vec{k} + \frac{m_e}{M} \vec{K} + \frac{e}{2} \vec{B}\times\vec{r} \ , \nonumber \\
    \vec{\pi}_p &= -\vec{k} + \frac{m_p}{M} \vec{K} - \frac{e}{2} \vec{B}\times\vec{r} \ .
    \label{GR8}
\end{align}
Notice that the dependence on the CM position $\vec{R}$ entirely cancels from $H$ expressed
in terms of the momenta $\vec{k}$ and $\vec{K}$. 

The terms in $H$ which depend on $\vec{K}$ give rise to a variety of interactions coupling
the CM motion to the internal structure such as the motional dc Stark effect in (\ref{G5}),
but these are very small corrections and not our primary focus here. We therefore set
$\vec{K} = 0$ in what follows. 

We now look in turn at these individual terms in the Breit Hamiltonian (\ref{GR1}) to see how they 
can contribute to the diamagnetic correction and at what order in $\alpha^2$ and $m_e/m_p$.
As we show in the explicit calculations in Section \ref{newsec 3}, these corrections arise in two ways
-- either directly in first order perturbation theory, for which we only need the terms of 
$O(B^2)$ in $H$, or in second-order perturbation theory where we also require terms in the
Hamiltonian independent of $B$ which will mix with the leading-order Hamiltonian $H_\text{dia}$
in (\ref{G6}).

First, setting $\vec{K} = 0$, the remaining terms in $H_\text{kin}$ are  
\begin{equation}
    H_\text{kin} = - \frac{1}{8 m_e^3}
    \big(\vec{\sigma}_e\cdot(\vec{k} - \frac{e}{2}\vec{B}\times\vec{r}\,) \big)^4
    - \frac{1}{8 m_p^3} 
    \big(\vec{\sigma}_p\cdot(\vec{k} + \frac{e}{2}\vec{B}\times\vec{r}\,)\big)^4\, 
    \label{GR9}
\end{equation}
The recoil term here is $O(\frac{m_e}{m_p})^3$ and can be neglected, leaving
\begin{align}
    H_\text{kin} = &-\frac{1}{8m_e^3} \Big(k^4 + \frac{e^2}{2} k^2 (\vec{B}\times\vec{r}\,)^2 \Big)\nonumber \\
    &- \frac{1}{2 m_e^2} \mu_B k^2 \vec{B}\cdot(\vec{L} + 2\vec{S}\,)  \nonumber \\
    & - \frac{1}{2m_e} \big(\mu_B \vec{B}\cdot (\vec{L}+ 2\vec{S}\,)\big)^2  + O(B^3) \ ,
    \label{GR10}
\end{align}
noting that for constant fields, $[k^2, \vec{B}\times\vec{r}]=0$ and
$[k^2,\vec{B}\cdot\vec{L}] =0$. 
The $O(B^2)$ diamagnetic term is
\begin{equation}
    H_{\text{dia},\text{kin}} = - \frac{e^2}{16 m_e^3} k^2 (\vec{B}\times\vec{r})^2 \ ,
    \label{GR11}
\end{equation}
which, as we explore below, gives a relativistic correction of $O(\alpha^2)$ to 
$\Delta E_\text{dia}^{(0)}$. We also find a similar relativistic correction to the
Zeeman interaction, and importantly for our work here, a quadratic Zeeman term,
\begin{equation}
    H_{\text{QZ},\text{kin}} = - \frac{1}{2m_e} \big(\mu_B \vec{B}\cdot (\vec{L}+ 2\vec{S})\big)^2 \ .
\label{GR11b}
\end{equation}
 
The Darwin and spin-spin interactions are independent of the magnetic field, but contribute
to the diamagnetic shift in second-order perturbation theory when combined with $H_\text{dia}$
in (\ref{G6}).  Neglecting recoil eeffects of $O(m_e/m_p)^2$, the Darwin Hamiltonian 
reduces to
\begin{equation}
    H_\text{D} = \frac{1}{8m_e^2} \alpha\,4\pi \delta^3(\vec{r}) \ ,
    \label{GR12}
\end{equation}
while its matrix element between $nS$ and $mS$ states (see (\ref{GP3})) is
\begin{equation}
    \langle nS| H_D |mS\rangle = \frac{1}{2 (n m)^{3/2}} \alpha^4 m_e \big(1 - 3\frac{m_e}{m_p}\big) \ ,
    \label{GR13}
\end{equation}
which is suppressed by the relativistic factor $O(\alpha^2)$ relative to the Rydberg energy
$R_H = \frac{1}{2}\alpha^2 m_e$.   In the same way, the corresponding matrix element for the
spin-spin Hamiltonian is $O(\alpha^4 \frac{m_e^2}{m_p})$, 
parametrically suppressed by $O(\alpha^2 \frac{m_e}{m_p})$ relative to $R_H$.

%Similarly, the hyperfine interaction in $H_\text{SS}$ is
%evaluated as
%\begin{equation}
%    \langle H_\text{SS} \rangle =  \frac{8}{3n^3} \alpha^4 \frac{m_e^2}{m_p} \vec{I}\cdot\vec{S}
%    \,\, +\,\, \ldots \ ,
%    \label{GR14}
%\end{equation}
%parametrically suppressed by $O(\alpha^2 \frac{m_e}{m_p})$ relative to $R_H$.

After making the substitutions (\ref{GR8}) in the spin-orbit Hamiltonian, it can be written
as the sum of two terms. First, the genuine $B$-independent spin-orbit interaction
\begin{equation}
    H_\text{SO}^\text{sp-orb} = \frac{\alpha}{2 m_e^2 r^3} 
    \Big(\big(1 + \frac{2m_e}{m_p}\big) \vec{L}\cdot\vec{S} 
    +  \frac{2m_e}{m_p} \big(1 + \frac{m_e}{2m_p}\big) \vec{L}\cdot\vec{I} \,\Big) \ ,
    \label{GR15}
\end{equation}
will also contribute to the diamagnetic effect in second order perturbation theory
at the same order as the Darwin term, but only for states with non-vanishing orbital
angular momentum. Since our interest here is in the $1S$ and $2S$ states in hydrogen,
we neglect these terms from now on.

The remaining terms in (\ref{GR5}) give an $O(\alpha^2)$ tensor Zeeman interaction,
\begin{align}
    H_\text{SO}^\text{Zeeman} = &~-\frac{\alpha}{2 m_e r} \big(1 -  \frac{2m_e}{m_p}\big) \mu_B
    B_i \Big[\delta_{ij} - \frac{r_i r_j}{r^2}\Big]S_j \nonumber \\  
    &~-\frac{2\alpha}{m_p r} \big(1 -  \frac{m_e}{2m_p}\big) \mu_B
    B_i \Big[\delta_{ij} - \frac{r_i r_j}{r^2}\Big]I_j \ ,
    \label{GR16}
\end{align}
where we have kept the leading recoil corrections.
In the limit $m_p \rightarrow \infty$, these terms, like those in $H_\text{kin}$ and $H_D$,
may be evaluated from the single-particle Dirac equation alone. 

Finally, the orbit-orbit interaction, with $\vec{K} = 0$, takes the form
\begin{equation}
    H_{OO} = -\frac{\alpha}{2 m_e m_p} \Big[\frac{1}{r} k^2 + 
    \frac{1}{r^3}\vec{k}\cdot\vec{r}\,\vec{r}\cdot \vec{k}
    - \frac{e^2}{4 r} (\vec{B}\times\vec{r})^2 \Big]_\text{sym} \ .
    \label{GR17}
\end{equation}
%Expanding the $[\ldots ]_\text{sym}$ bracket gives
%\begin{equation}
%\begin{split}
%    H_\text{OO}|_{B=0} = -\frac{\alpha}{2 m_e m_p} \Big[\frac{1}{2} \{k^2,\frac{1}{r}\} + \frac{1}{2r^3}\{r^2,k^2\} - \frac{1}{r^3} L^2 \\
%    - \frac{3i}{2 r^3} (\vec{r}\cdot\vec{k} + \vec{k}\cdot\vec{r}) - \frac{3}{2 r^3}] \ ,
%\end{split}
%    \label{GR18}
%\end{equation}
This has a $B=0$ contribution relevant for second-order perturbation theory,
together with a new diamagnetic term,
\begin{equation}
    H_{\text{dia},\text{OO}} = \frac{\alpha}{8 m_e m_p r} e^2 (\vec{B}\times\vec{r})^2 \ .
    \label{GR19}
\end{equation}
Parametrically, these give contributions of $O(\alpha^2 \frac{m_e}{m_p})$ compared to the leading
terms $R_H$ and $\Delta E_\text{dia}^{(0)}$ respectively, reflecting both relativistic and recoil factors.

\section{\label{newsec 3}Perturbation Theory and the Diamagnetic Shift}

Our primary focus here is in the diamagnetic contributions to the $1S$--$2S$ transition in trapped
hydrogen and antihydrogen. In this section, we evaluate the magnitude of the diamagnetic shift 
in the transition frequency in 1st and 2nd order perturbation theory, presenting our results
for hydrogen.

\subsection{1st Order Perturbation Theory}

From the systematic inspection of the relativistic and recoil effects described
by the Breit Hamiltonian, we have identified three diamagnetic terms, $H_\text{dia}$ in (\ref{G6}),
$H_{\text{dia},\text{kin}}$ in (\ref{GR11}) and
$H_{\text{dia},\text{OO}}$ in (\ref{GR19}).

Evaluating their expectation values in an $nS$ state requires the following 
formulae:  $\langle r^2\rangle = \frac{1}{2} n^2 (5n^2 + 1) a_0^2$, 
$\langle k^2 r^2\rangle = \frac{1}{2}(n^2 - 1)$ (so vanishes for $1S$) and 
$\langle r \rangle = \frac{3}{2}n^2 a_0$, with $a_0$ here evaluated with the reduced mass, 
$a_0 \rightarrow 1/\alpha \mu$.
For the $1S$--$2S$ transition frequencies, this gives
\begin{align}
    \Delta E_\text{dia}^{(0)}& = \frac{13}{4} \frac{e^2 B^2}{m_e^3} \frac{1}{\alpha^2} 
    \big(1 + 3\frac{m_e}{m_p}\big) \ , 
    \label{GR20} \\[8pt]
    \Delta E_{\text{dia},\text{kin}}^{(1)} &= - \frac{1}{16} \frac{e^2 B^2}{m_e^3} \ ,
    \label{GR21} \\[8pt]
    \Delta E_{\text{dia},\text{OO}}^{(1)} &= \frac{3}{8} \frac{e^2 B^2}{m_e^3} \frac{m_e}{m_p} 
    \label{GR22}
\end{align}
Note that we have written $\Delta E_\text{dia}^{(0)}$ in this form (rather than with $1/\mu^3$)
to make the recoil effect explicit. 

These are not the only terms of $O(B^2)$, however. Even for the $nS$ states, where $L=0$, the
quadratic Zeeman term (\ref{GR11b}) contributes a \textit{state-independent} diamagnetic shift,
\begin{equation}
E_{\text{QZ},\text{kin},nS}^{(1)} = - \frac{1}{8} \frac{e^2 B^2}{m_e^3} \ .
\label{GRQZ}
\end{equation}
This is of the same relative order in $\alpha^2$ as the other $O(B^2)$ correction in (\ref{GR21}). 
It makes the same negative correction to the diamagnetic term for both the $1S$ and $2S$ states
so does not affect the $1S$--$2S$ transition itself. 

These show the expected hierarchy, shared by the corresponding terms 
with $\vec{B}=0$, \textit{viz}.
\begin{align}
    \Delta E^{(0)} &= -\frac{3}{4} R_H \big(1 + \frac{m_e}{m_p}\big) \ , \\[4pt]
    \Delta E_\text{kin}|_{B=0} &= \frac{67}{64} \alpha^2 R_H \ , ~~~~
    \Delta E_\text{OO}|_{B=0} = \frac{27}{8} \alpha^2 \frac{m_e}{m_p} R_H \ ,
    \label{GR22b}
\end{align}
with the Rydberg energy $R_H = \frac{1}{2}\alpha^2 m_e$.
The recoil correction to the elementary diamagnetic effect is down by $O(\frac{m_e}{m_p})$,
the relativistic correction from the kinematic term is $O(\alpha^2)$, while the correction
from the relativistic orbit-orbit interaction has a further recoil suppression giving
$O(\alpha^2 \frac{m_e}{m_p})$. 

In terms of frequencies, this gives
\begin{align}
    \Delta E_\text{dia}^{(0)} &= 387,044.2    +   633.4 \nonumber \\[4pt]
    &= 387,677.6 ~\text{Hz} ~ (B/1\text{T})^2 \ ,
    \label{GR23} \\[6pt]
    \Delta E_{\text{dia},\text{kin}}^{(1)} &=  -0.4 ~\text{Hz} ~  (B/1\text{T})^2 \ ,
    \label{GR24}\\[6pt]
    \Delta E_{\text{dia},\text{OO}}^{(1)} &=  1.3 ~\text{mHz} ~ (B/1\text{T})^2 \ ,
    \label{GR25}
\end{align}
The $O(\frac{m_e}{m_p})$ recoil correction in $\Delta E_\text{dia}^{(0)}$ is an important corection
at the level of  current and forthcoming experiments.
The $\Delta E_{\text{dia},\text{kin}}^{(1)}$ contribution is small, but will start to become important 
as the experimental precision approaches 1 Hz, corresponding to a hydrogen or antihydrogen $1S$--$2S$ 
frequency measurement at 1 part in $10^{15}$.
The orbit-orbit correction $\Delta E_{\text{dia},\text{OO}}^{(1)}$ on the other hand, which is suppressed
by a further recoil factor $\frac{m_e}{m_p}$, remains inaccessible in foreseeable experiments.

However, these direct expectation values in first-order perturbation theory are not the only,
or indeed the main, contributions to the overall diamagnetic shift and important contributions
arise in second-order perturbation theory.

\subsection{2nd Order Perturbation Theory \label{2PT}}

Relativistic corrections change the wave functions used in calculating the expectation values 
in (\ref{GR20})--(\ref{GR22}) and these changes should be taken into account in determining
the full diamagnetic shift.  Equivalently, the diamagnetic effect receives important relativistic
corrections at second order in perturbation theory, which we evaluate in this section.

To set this up, write the full Breit Hamiltonian as $H = H_0|_{B=0} + H_\text{pert}$,
so $H_\text{dia}$ defined in (\ref{G6}) is included in $H_\text{pert}$ along with the relativistic 
terms in (\ref{GR1}). In second order perturbation theory, the energy level shifts of the
$nS$ states are
\begin{align}
    E_{nS}^{(2)} = &\sum_{m\neq n} \frac{1}{E_{nS}^{(0)}-E_{mS}^{(0)}} \times \nonumber \\
    &\langle\psi_{nS}^{(0)}| H_\text{pert}|\psi_{mS}^{(0)}\rangle \,\langle\psi_{mS}^{(0)}| H_\text{pert} 
    |\psi_{nS}^{(0)}\rangle \ .
\label{GP1}
\end{align}

We are interested in the corrections to the diamagnetic shift, so one factor of $H_\text{pert}$
is replaced by $H_\text{dia}$. Since the dimensionless ratio $e B/ m_e^2 = 2.265\times 10^{-10}$ at
$B = 1 \text{T}$, we can work to $O(B^2)$ and so retain only terms independent of $\vec{B}$ in the remaining 
factor of $H_\text{pert}$ in (\ref{GP1}). They should also be independent of $\vec{L}$ since we
are considering $S$ states.  This leaves
\begin{align}
    E_{\text{dia},nS}^{(2)} = &2\,\sum_{m\neq n} \frac{1}{E_{nS}^{(0)}-E_{mS}^{(0)}} \times \nonumber \\
    &\langle\psi_{nS}^{(0)}| H_\text{kin}|_{B=0} + H_\text{D} + H_\text{SS} + H_\text{OO}|_\text{B=0}|\psi_{mS}^{(0)}\rangle \, \nonumber \\
    &~\times \langle\psi_{mS}^{(0)}| H_\text{dia} |\psi_{nS}^{(0)}\rangle \ .
\label{GP2}
\end{align}

To estimate the relative size of these corrections, notice first that the energy denominators
give a factor $\sim 1/R_H$. As we saw above, the matrix elements of $H_\text{kin}|_{B=0}$ and 
$H_\text{D}$ are both $\sim \alpha^2 R_H$, so these terms contribute a relativistic correction of
$O(\alpha^2)$ to $\Delta E_\text{dia}^{(0)}$. As noted in Section \ref{sec: Graham Rel}, the perturbations
$H_\text{SS}$ and $H_\text{OO}|_{B=0}$ both have matrix elements $\sim \alpha^2 \frac{m_e}{m_p} R_H$.
Their contributions to the diamagnetic shift are therefore of $O(\alpha^2 \frac{m_e}{m_p})$,
suppressed by an additional recoil factor $\frac{m_e}{m_p}$ compared to those from
$H_\text{kin}|_{B=0}$ and $H_\text{D}$.  The dominant relativistic correction to $\Delta E_\text{dia}^{(0)}$ 
in second order perturbation theory is therefore
\begin{align}
     E_{\text{dia},nS}^{(2)} = 2 \, \sum_{m\neq n}\frac{1}{E_{nS}^{(0)}-E_{mS}^{(0)}}
     &\langle\psi_{nS}^{(0)}|H_\text{kin}|_{B=0} + H_\text{D}|\psi_{mS}^{(0)}\rangle  \nonumber \\
     &\times \langle\psi_{mS}^{(0)}| H_\text{dia}|\psi_{nS}^{(0)}\rangle \ ,
    \label{GP3}
\end{align}
where recall
\begin{equation}
    H_\text{kin}|_{B=0} = - \frac{1}{8 m_e^3} k^4 , ~~~~~~
    H_\text{D} = \frac{1}{8 m_e^2} \, 4\pi \delta^3(\vec{r}) \ .
\label{GP4}
\end{equation}

We used two separate methods to compute the sum over states, as described in the next two sections.

\subsection{\label{sec: numerical}Numerical calculations}

First, we performed the sum entirely numerically. To do this, energies up through continuum states need 
to be taken into account. However, there are an infinite number of bound hydrogen states between the 
ground state and the continuum. Using the usual hydrogen states would prevent the sum from converging, 
and would not smoothly transition to continuum states to complete the calculation.

To circumvent these issues we placed the atom inside an infinite potential, located at a large enough 
radius that the $1S$ and $2S$ states would not be affected. We then numerically solved for the resulting 
eigenstates and their energies. This had the effect of shifting the energy of the higher-$n$ states upwards, 
so that using those new states as a basis probes the continuum energy range. The sum now converges in a 
finite number of terms.

By writing the eigenstates as $\psi_{ns}=\frac{u_{ns}(r)}{r}Y_{00}(\Omega)$, we used discrete points 
to numerically solve for the radial functions $u_{ns}(r)$. We then numerically performed the integrals 
in (\ref{GP3}) and performed the sum over the $mS$ states. Convergence was tested by decreasing the 
radial step size, increasing the radius of the infinite potential, and increasing the number of states 
summed over. 

Our final results set the location of the infinite well to be $50a_0$ with 8000 steps in $r$ and 
a sum over the first $200$ states, and with these parameters our results converged within 0.01 Hz. 
The results are shown below in Table \ref{table: numerical}.

\begin{table}[h]
    \centering
    \begin{tabular}{|c|c|c|c|}
         \hline State & $H_\text{kin}$ corr. & $H_D$ corr. & Total \\
         \hline 1S & -4.2 Hz & 2.9 Hz & -1.3 Hz \\
         \hline 2S & -37.1 Hz & 21.7 Hz & -15.4 Hz \\
         \hline Transition & -32.8 Hz & 18.8 Hz & -14.0 Hz \\ \hline
    \end{tabular}
    \caption{\label{table: numerical} Numerical results for 2nd order perturbation theory in units 
of Hz $(B/1\text{T})^2$. Note that the factor from the magnetic field is not explicitly included in the table. 
Column 2 shows the correction that comes from integrating over the $H_\text{kin}$ contribution in (\ref{GP3}), 
column 3 shows the correction for the $H_D$ contribution, and column 4 shows the total relativistic correction
$E_{\text{dia},nS}^{(2)}$.}
\end{table}

\subsection{\label{D-L}The Dalgarno-Lewis method}

The second method consists of first finding an analytic solution for the first-order correction 
$|\psi_{nS}^{(1)}\rangle$ to the wave function due to the diamagnetic perturbation $H_\text{dia}$.
This is defined as
\begin{equation}
    |\psi_{nS}^{(1)}\rangle = \sum_{m\neq n} \frac{1}{E_{nS}^{(0)}-E_{mS}^{(0)}}|\psi_{mS}^{(0)}\rangle
    \langle\psi_{mS}^{(0)}|H_\text{dia}|\psi_{nS}^{(0)}\rangle \ .
    \label{GDL1}
\end{equation} 
Given $|\psi_{nS}^{(1)}\rangle$, the energy level corrections in second order perturbation theory
follow immediately from (\ref{GP3}), that is,
\begin{equation}
E_{nS}^{(2)} = 2 \langle \psi_{nS}^{(0)}|H_\text{kin}|_{B=0} + H_\text{D}|\psi_{nS}^{(1)}\rangle \ .
    \label{GDL2}
\end{equation}

The Dalgarno-Lewis method \cite{Dalgarno} offers a way to determine $|\psi_{nS}^{(1)}\rangle$ directly as the solution
of a differential equation without explicitly performing the sum over states in (\ref{GDL1}).
It is straightforward to verify from (\ref{GDL1}) that $|\psi_{nS}^{(1)}\rangle$ satisfies the
Dalgarno-Lewis equation,
\begin{equation}
    (H_0 - E_{nS}^{(0)}) |\psi_{nS}^{(1)}\rangle  = -(H_\text{dia} - E_{nS}^{(1)}) |\psi_{nS}^{(0)}\rangle \ ,
    \label{GDL3}
\end{equation}
where $E_{nS}^{(1)} = \langle \psi_{nS}^{(0)}|H_\text{dia}|\psi_{nS}^{(0)}\rangle$ is the first-order energy 
correction due to $H_\text{dia}$, as given in (\ref{G10}) and (\ref{G11}).

The Dalgarno-Lewis equation is transformed into a differential equation by making the ansatz
\begin{equation}
    |\psi_{nS}^{(1)}\rangle = \big( f_{nS}(r) + g_{nS}(r) Y_{20}\,\big) |\psi_{nS}^{(0)}\rangle \ .
    \label{GDL4}
\end{equation}
The need for the spherical harmonic $Y_{20}$ is apparent from 
the diamagnetic perturbation $H_\text{dia}$. However, it is immediately clear from (\ref{GDL2}) that
this term does not contribute to the energy shift $E_{nS}^{(2)}$, so we do not need to evaluate
$g_{nS}(r)$ here. Substituting into (\ref{GDL3}), the remaining radial functions $f_{nS}(r)$ satisfy 
\begin{equation}
    -\frac{1}{2\mu} \big( \nabla^2 f_{nS} + 
    2 \vec{\nabla} f_{nS} \cdot \vec{\nabla}\big(\log \psi_{nS}^{(0)}\big)\, \big)
    = - \frac{e^2 B^2}{12\mu} \big( r^2 - \langle r^2\rangle\big) \ .
    \label{GDL5}
\end{equation}
The Dalgarno-Lewis equation only determines $|\psi_{nS}^{(1)}\rangle$ up to the addition of a term
proportional to the unperturbed wave function $|\psi_{nS}^{(0)}\rangle$. The constant of proportionality
is fixed by demanding orthogonality, $\langle\psi_{nS}^{(0)}\,|\,\psi_{nS}^{(1)}\rangle = 0$, according to the
standard perturbation theory prescription. 

The equation is then readily solved with a power series for $f_{nS}(r)$. For the $1S$ state,
\begin{equation}
\begin{split}
    |\psi_{1S}^{(1)}\rangle = \,
    \frac{1}{\alpha^4} &\frac{e^2 B^2}{12 \mu^4}\frac{1}{\sqrt{\pi a_0^3}} \,\,\times \\
    &\bigg[-\frac{1}{3}\bigg(\frac{r}{a_0}\bigg)^3
    -\bigg(\frac{r}{a_0}\bigg)^2 +\frac{11}{2}\bigg]e^{-r/a_0} \ ,
\end{split}
    \label{GDL6}
\end{equation}
and for the $2S$ state,
\begin{equation}
\begin{split}
    |\psi_{2S}^{(1)}\rangle = 
    \frac{1}{\alpha^4} &\frac{e^2 B^2}{12\mu^4} \frac{1}{4\sqrt{2\pi a_0^3}}\,\, 
    \bigg[\frac{2}{3}\bigg(\frac{r}{a_0}\bigg)^4+\frac{14}{3}\bigg(\frac{r}{a_0}\bigg)^3 \\
    &- 28\bigg(\frac{r}{a_0}\bigg)^2
    - 328\frac{r}{a_0}+656\bigg]e^{-r/(2a_0)} \ .
\end{split}
    \label{GDL7}
\end{equation}

The second order diamagnetic energy corrections are then found from (\ref{GDL2}) as
\begin{equation}
E_{\text{dia},1S}^{(2)} = -\frac{5}{6} \alpha^2  E_{\text{dia},1S}^{(0)}  \ ,
\label{GDL8}
\end{equation}
and
\begin{equation}
E_{\text{dia},2S}^{(2)} =  -\frac{29}{42} \alpha^2  E_{\text{dia},2S}^{(0)}  \ ,
\label{GDL9}
\end{equation}
neglecting recoil corrections of $O(\alpha^2 \frac{m_e}{m_p})$.
These analytic expressions are in agreement with the numerical results in Table \ref{table: numerical}
to within $0.1\, \text{Hz}\, (B/1\text{T})^2$.

\subsection{Summary of Results}

This shows that the numerical method in Section \ref{sec: numerical} converges to the analytical results within 0.1 Hz. 
This is promising in terms of the ability to apply this method to situations where an analytical solution 
is prohibitively difficult to find or does not exist. 

Then, combining with the 1st order results from (\ref{GR21}),
the total shifts are as shown in Table \ref{table: full results}.

\begin{table} [h]
\centering
\begin{tabular}{|c|c|c|c|c|}
     \hline Shift & 1st order P.T. & 2nd order P.T. & QZ & Total\\ \hline
     1S & 0 Hz & -1.3 Hz & -0.8 Hz & -2.1 Hz \\ \hline
     2S & -0.4 Hz & -15.4 Hz & -0.8 Hz  & -16.6 Hz \\ \hline
     Transition & -0.4 Hz & -14.0 Hz & 0 Hz & -14.4 Hz \\ \hline
\end{tabular}
\caption{\label{table: full results}Results for the shift in energy levels due to 
relativistic corrections to the diamagnetic effect, including the quadratic
Zeeman contribution, in units of Hz ($B$/1T)$^2$. 
Note that the factor from the magnetic field is not explicitly included in the table. 
Column 2 shows the results from (\ref{GR21}) for $2S$ (noting that the 1st order P.T.~shift 
vanishes for $1S$), 
and column 3 shows the results from (\ref{GDL8}) and (\ref{GDL9}), and column 4 is from (\ref{GRQZ}). }
\end{table}

We therefore expect the $1S$--$2S$ transition frequency to be shifted by -14.4 Hz at $B = 1\,\text{T}$ 
due to the diamagnetic effect.

\section{\label{sec: Dirac} Dirac Theory}

An alternative, complementary, approach to determining the diamagnetic shift is to start 
from the the full Dirac Hamiltonian (\ref{GD1}), (\ref{GD2}) 
and apply perturbation theory directly in the 4-component spinor formalism. 

This captures relativistic effects to all orders in $\alpha^2$, rather than simply 
the leading order term in the relativistic expansion encoded in the Breit Hamiltonian. 
QED field theoretic effects from vacuum polarisation and self-energy loop diagrams, which are
suppressed by further powers of $\alpha$, are not included. 
On the other hand, this approach is not readily extended to describe the $O(m_e/m_p)$ recoil effects
considered above, and the clear physical interpretation of individual contributions exhibited in
the Breit Hamiltonian is hidden in the Dirac formalism.  In this section, therefore, we restrict
to the limit $m_p \rightarrow \infty$, and analyse the diamagnetic effect in single-particle
relativistic quantum mechanics.

\subsection{Coulomb states}

The spinor wave function for the electron in the Coulomb field of the nucleus (proton)
is expressed in terms of spinor spherical harmonics $\Omega_{\kappa m_j}(\theta,\phi)$ \cite{Szmytkowski} 
as
\begin{equation}
\psi_{n \kappa m_j}(\vec{r}) = \begin{pmatrix} g_{n \kappa}(r) \Omega_{\kappa m_j} \\[4pt]
i f_{n \kappa}(r) \Omega_{-\kappa m_j} \end{pmatrix} \ ,
\label{Dir1}
\end{equation}
where 
\begin{equation}
\Omega_{\kappa m_j}(\theta,\phi) = \sum_{m_\ell,m_s} C_{\ell m_\ell, \tfrac{1}{2} m_s}^{j m_j} \,
Y_{\ell m_\ell}(\theta,\phi)\,\chi_{m_s} \ ,
\label{Dir2}
\end{equation}
with $\chi_{m_s}$ a 2-component Pauli spinor describing the electron spin.
The $\Omega_{\kappa m_j}(\theta,\phi)$ are orthonormal under solid angle integration and
satisfy the important identity \cite{Szmytkowski}
\begin{equation}
\Omega_{-\kappa m_j} = - \frac{1}{r}\vec{\sigma}\cdot\vec{r}\,\, \Omega_{\kappa m_j} \ .
\label{Dir3}
\end{equation}
The quantum number $\kappa$ is the eigenvalue of the conserved relativistic angular
momentum operator $\mathcal{K}$, where
\begin{equation}
\mathcal{K} = \begin{pmatrix}\vec{\sigma}\cdot\vec{L} + 1 &0 \\ 0&-(\vec{\sigma}\cdot\vec{L}+1)
\end{pmatrix} \ , ~~~~~~
\mathcal{K} \psi_{n \kappa m_j} = - \kappa \psi_{n \kappa m_j}
\label{Dir4}
\end{equation}
and takes the values $\kappa = \pm (j + \frac{1}{2})$ for $\ell = j \pm \frac{1}{2}$.
For an $S_{1/2}$ state, therefore, $\kappa = -1$.

The wave functions are eigenstates of the Dirac Hamiltonian in the Coulomb potential
$V = - \frac{\alpha}{r}$,
\begin{equation}
\begin{pmatrix} m_e + V - E  & \vec{\sigma}\cdot\vec{p} \\[4pt]
\vec{\sigma}\cdot\vec{p} & -m_e + V -E \end{pmatrix} \psi_{n \kappa m_j} = 0 \ ,
\label{Dir5}
\end{equation}
and using the useful identity
\begin{equation}
\vec{\sigma}\cdot \vec{p} = \frac{1}{r^2} \vec{\sigma}\cdot\vec{r} \big(\vec{r}\cdot\vec{p}
+ i \vec{\sigma}\cdot\vec{L}\big)
\label{Dir6}
\end{equation}
and with $\frac{1}{r} \vec{r}\cdot\vec{p} \rightarrow -i \frac{\partial}{\partial r}$, the
radial functions are determined as the solutions of the coupled equations (see, {\it e.g.}
\cite{Bjorken})
\begin{align}
&g' + \frac{(\kappa + 1)}{r} g + (-m_e +V -E) f = 0 \ , \nonumber \\[4pt]
&f' - \frac{(\kappa - 1)}{r} f - (m_e + V - E) g = 0 \ .
\label{Dir7}
\end{align}
The solutions of these equations for the $1S_{1/2}$ and $2S_{1/2}$ states are given in 
the Appendix.

\subsection{Diamagnetic perturbation}

The magnetic perturbation in the Dirac Hamiltonian is given in (\ref{GD1}), (\ref{GD2}),
\begin{equation}
H_B = \begin{pmatrix} 0 & \frac{e}{2} \vec{\sigma}\cdot(\vec{B}\times\vec{r}) \\[6pt]
\frac{e}{2} \vec{\sigma}\cdot(\vec{B}\times\vec{r}) &0 \end{pmatrix} \,=\, 
 -\frac{e}{2} \vec{B}\cdot(\vec{\alpha}\times\vec{r}) \ .
\label{Dir8}
\end{equation}
This is linear in $B$, and the entire $O(B^2)$ correction to the energy is given
in 2nd order perturbation theory for the $nS_{1/2}$ states as
\begin{equation}
E_{\text{dia},nS} = \frac{e^2 B^2}{4} \sum_{\psi\neq \psi_{nS}} 
\frac{\langle \psi_{nS}|(\vec{\alpha}\times\vec{r})_z|\psi\rangle
\langle\psi|(\vec{\alpha}\times\vec{r})_z|\psi_{nS}\rangle}{E_\psi - E_{nS}} \ ,
\label{Dir9}
\end{equation}
where the sum is over the entire spectrum of Dirac states except $\psi_{nS} \equiv \psi_{n \kappa m_j}$
with $\kappa=-1$. Note that this includes all the $O(B^2)$ contributions, without distinguishing
between the diamagnetic and quadratic Zeeman terms encountered earlier, and includes both leading
and relativistic corrections.

As in Section \ref{D-L}, however, we circumvent the sum over states by applying the Dalgarno-Lewis method 
to determine the 1st order perturbed wave function as the solution of a differential equation
for the $f_{n\kappa}(r)$ and $g_{n\kappa}(r)$ coefficients.
The first step is to simplify the action of the perturbation $H_B$ on the unperturbed states,
in general
\begin{equation}
H_B \psi_{n \kappa m_j} = -\frac{e}{2} \vec{B}\cdot 
\begin{pmatrix} i f_{n\kappa} \,\vec{\sigma}\times\vec{r}\,\, \Omega_{-\kappa m_j} \\[4pt]
g_{n\kappa}\,\vec{\sigma}\times\vec{r}\,\, \Omega_{\kappa m_j}\end{pmatrix} \ .
\label{Dir10}
\end{equation}
Using (\ref{Dir3}) and the key identity 
\begin{equation}
i\, \vec{\sigma}\times\vec{r} = \vec{r} - \vec{\sigma}\, (\vec{\sigma}\cdot\vec{r}\,) \ ,
\label{Dir11}
\end{equation}
this simplifies to 
\begin{equation}
H_B \psi_{n \kappa m_j} = -\frac{eB}{2} \begin{pmatrix}
r f_{n \kappa} \big(\sigma_z \,\Omega_{\kappa m_j} + \cos\theta \,\Omega_{-\kappa m_j}\big) \\[6pt]
-ir g_{n \kappa} \big(\sigma_z \,\Omega_{-\kappa m_j} + \cos\theta\, \Omega_{\kappa m_j}\big)
\end{pmatrix} \ ,
\label{Dir12}
\end{equation}
where $\theta$ is the angle between $\vec{r}$ and the quantisation axis aligned with $\vec{B}$.

The terms involving the spinor spherical harmonics can be simplified using the Clebsch-Gordan
coefficients in the defining equation (\ref{Dir2}). On symmetry grounds the
diamagnetic shift is independent of the sign of $m_j$, so taking $m_j= \tfrac{1}{2}$ without
loss of generality and considering the $nS$ states ($\kappa = -1$), we find after some calculation that
\begin{align}
&H_B\psi_{n,-1,1/2} = \nonumber \\[4pt]
&-\frac{eB}{2}\bigg[
\frac{2}{3} \begin{pmatrix} r f_{n,-1} \,\Omega_{-1,1/2} \\[4pt]
ir g_{n,-1} \,\Omega_{1,1/2} \end{pmatrix} ~+~ 
\frac{\sqrt{2}}{3} \begin{pmatrix}
r f_{n,-1} \,\Omega_{2,1/2} \\[4pt]
ir g_{n,-1} \,\Omega_{-2,1/2} \end{pmatrix} \bigg] \ .
\label{Dir13}
\end{align}
The key point here is that the perturbation mixes states with $\kappa = -1$, corresponding to $S_{1/2}$,
and states with $\kappa = 2$, corresponding to $D_{3/2}$. This possibility is clear from the vector
nature of $(\vec{\alpha}\times \vec{r}\,)$ and is compatible with $\Delta j = 1$. Both channels therefore
contribute to the sum over states in the 2nd order perturbation formula (\ref{Dir9}) and the 
corresponding Dalgarno-Lewis state.

We also need the expectation value of $H_B$ in the unperturbed states as input to the Dalgarno-Lewis
equation, though of course this is important in its own right as giving the relativistic corrections
to the bound-state electron $g$-factors in the Zeeman shifts. In this case the $D_{3/2}$ state does
not contribute, leaving simply
\begin{equation}
E_{\text{Zeeman},nS} = -\frac{eB}{2} \frac{4}{3} \int_0^\infty dr\, r^3 \, g_{n,-1} f_{n,-1} \ ,
\label{Dir14}
\end{equation}
and with $E_{\text{Zeeman},nS} = -g_e \mu_B B m_j$ we find
\begin{equation}
g_{e,1S} = \frac{2}{3} (1 + 2\gamma) \ , ~~~~~~ g_{e,2S} = \frac{2}{3} (1 + n^*) \ .
\label{Dir15}
\end{equation}

\subsection{Dalgarno-Lewis method}

The Dalgarno-Lewis method of finding the 1st order perturbed wave function generalises immediately
to the Dirac 4-spinor formalism. For the $nS$ states (again setting $m_j = \frac{1}{2}$),
\begin{equation}
(H_0 - E_{nS})\, \delta \psi = -(H_B - E_{B,nS}^{(1)}) \,\psi_{n, -1, 1/2} \ .
\label{Dir16}
\end{equation}
The perturbed wave function $\delta \psi$ decomposes into $S_{1/2}$ and $D_{3/2}$ parts as in 
(\ref{Dir13}),
\begin{equation}
\delta\psi = \begin{pmatrix} \delta g_S\, \Omega_{-1,1/2} \\[4pt] i \,\delta f_S\, \Omega_{1,1/2} \end{pmatrix}
~+~ \begin{pmatrix} \delta g_D\, \Omega_{2,1/2} \\[4pt] i \,\delta f_D\, \Omega_{-2,1/2} \end{pmatrix}\ .
\label{Dir17}
\end{equation}
Substituting into (\ref{Dir16}), and using (\ref{Dir7}) together with (\ref{Dir13}), (\ref{Dir15}) for the
source terms on the r.h.s., gives the following first-order differential equations for the coefficient
functions. The $S_{1/2}$ and $D_{3/2}$ channels separate, and for the $S_{1/2}$ channel,
\begin{align}
&\delta g'_S + (-m_e + V - E_{1S}) \,\delta f_S  \nonumber \\[4pt]
&~~~~~~~~~~~~~~~~~~~=\,\frac{eB}{2m_e} \Big( \frac{2}{3} m_e r\, g_{1S} \,+\, 
\frac{1}{3} (1+2\gamma) f_{1S} \Big) \ , \nonumber\\[6pt]
&\delta f'_S + \frac{2}{r} \delta f_S - (m_e + V - E_{1S})\, \delta g_S \nonumber \\[4pt]
&~~~~~~~~~~~~~~~~~~~=\, -\frac{eB}{2m_e} \Big(
\frac{2}{3} m_e r\, f_{1S} + \frac{1}{3}(1+2\gamma) g_{1S} \Big) \ ,
\label{Dir18}
\end{align}
while for the $D_{3/2}$ channel, noting that the $E_{B,nS}^{(1)}$ subtraction term does not contribute
in this channel,
\begin{align}
&\delta g'_D + \frac{3}{r}\delta g_D + (-m_e + V - E_{1S}) \,\delta f_D  \nonumber \\[4pt]
&~~~~~~~~~~~~~~~~~~~~~~~~~~~~~~~~~=\,-\frac{eB}{2m_e} \,\frac{\sqrt{2}}{3} m_e r\, g_{1S}\ ,\nonumber\\[6pt]
&\delta f'_D - \frac{1}{r} \delta f_D - (m_e + V - E_{1S})\, \delta g_D \nonumber \\[4pt]
&~~~~~~~~~~~~~~~~~~~~~~~~~~~~~~~~~=\, \frac{eB}{2m_e}\, \frac{\sqrt{2}}{3} m_e r\, f_{1S} \ .
\label{Dir19}
\end{align}
Corresponding equations hold for the $2S$ perturbation with the appropriate substitutions
of $E_{2S}$ and $g_{e,2S}$ from (\ref{A4}) and (\ref{Dir15}).

\subsection{Diamagnetic shift}

The final step is to evaluate the total $O(B^2)$ energy level shift, denoted here by $E_\text{dia}$,
from
\begin{equation}
E_\text{dia}  = \langle \psi_{nS} | H_B | \delta \psi\rangle \ ,
\label{Dir20}
\end{equation}
where $\langle \psi| H_B$ can be read off immediately from (\ref{Dir13}). Orthonormality of the
spinor spherical harmonics together with (\ref{Dir17}) then gives immediately,
\begin{align}
E_{\text{dia},nS} =  -\frac{eB}{2} \int_0^\infty dr\,r^3 &\Big[ \frac{2}{3} ( f_{nS} \,\delta g_S 
+ g_{nS}\, \delta f_S) \nonumber \\[4pt]
&~~+ \frac{\sqrt{2}}{3}( f_{nS} \,\delta g_D + g_{nS}\, \delta f_D) \Big] \ .
\label{Dir21}
\end{align}
This may be evaluated using the explicit forms for the unperturbed $1S$ and $2S$ wave functions
in Appendix \ref{Appendix A} and the solutions of the Dalgarno-Lewis equations (\ref{Dir18}),
(\ref{Dir19}). 

Unlike the earlier application of the Dalgarno-Lewis method in the relativistic expansion, 
in this case the solutions of the coupled differential equations for $g_S$, $f_S$ and for 
$g_D$, $f_D$ do not in general admit an analytic form in terms of relatively simple special functions. 
However, we can reproduce our earlier results for the $O(\alpha^2)$ relativistic corrections exactly
by systematically expanding the wave functions in (\ref{Dir18}) and (\ref{Dir19}) in powers of 
$\alpha^2$ and evaluating the resulting differential equations analytically order by order.
We show some details of this calculation in Appendix \ref{Appendix A}.

Here, we instead solve the full Dalgarno-Lewis equations numerically, the results therefore being
valid to all orders in $\alpha^2$.
To present this, and compare with our earlier results using the relativistic expansion,
we write the diamagnetic shift as (with the notation of \cite{russians})
\begin{equation}
E_{\text{dia},nS} = g_{nS}^{(2|0)} \,\frac{e^2 B^2}{4 m_e^3}  \ , 
\label{Dir22}
\end{equation}
where our earlier results corespond to
\begin{align}
g_{1S}^{(2|0)} &= \frac{1}{\alpha^2} - \Big(\frac{5}{6} + \frac{1}{2} + 0\Big)
= \frac{1}{\alpha^2} - \frac{4}{3} \ , \nonumber\\[4pt]
g_{2S}^{(2|0)} &= \frac{14}{\alpha^2} - \Big(\frac{29}{3} + \frac{1}{2} + \frac{1}{4}\Big)
= \frac{14}{\alpha^2} - \frac{125}{12} \ ,
\label{Dir23}
\end{align}
In the parentheses, the first factor is the 2nd order `pure diamagnetic' contribution
in (\ref{GDL8}), (\ref{GDL9}),
the second factor is the quadratic Zeeman shift (\ref{GRQZ}),
while the third factor is the 1st order perturbation theory contribution from (\ref{GR21})
(see also (\ref{GR24})) recalling that this vanishes in the $1S$ state.

\begin{table}
\begin{center}
\begin{tabular}{|c|c|c|c|c|}
\hline
{} & $S_{1/2}$ channel  & $D_{3/2}$ channel  & Total $g_{nS}^{(2|0)}$ & $c_{nS}^{(1)}$  \\
\hline
{}&{}&{}&{}&{} \\
1S & 12,518.1878 & 6,259.3439 & 18,777.5317 & -1.3333 \\[6pt]
2S & 175,262.2962 & 87,631.3981 & 262,893.6943 & -10.4167 \\[4pt]
\hline
\end{tabular}
\end{center}
\caption{\label{Table DDL} The values of the coefficient $g_{nS}^{(2|0)}$ in the diamagnetic shift
calculated using the Dalgarno-Lewis method in the Dirac formalism. The results for the individual
channels shown in (\ref{Dir21}) are shown. The CODATA 2022 value
$1/\alpha = 137.035999$ is used throughout \cite{RevModPhys.97.025002}.
 }
\end{table}
The results for the Dirac Dalgarno-Lewis evaluation are shown in Table \ref{Table DDL}.
The numerical analysis has to be done to high precision to extract the small relativistic corrections
from the $O(1/\alpha^2)$ enhanced leading term, and we find, writing
\begin{equation}
g_{nS}^{(2|0)} = c_{nS}^{(0)} \,\frac{1}{\alpha^2} + c_{nS}^{(1)}  +\ldots \ ,
\label{Dir24}
\end{equation}
with $c_{1S}^{(0)} = 1$, $c_{2S}^{(0)} = 14$, that the leading relativistic corrections are
\begin{equation}
c_{1S}^{(1)} = -1.3333   = -\frac{4}{3}\ ,  ~~~~
c_{2S}^{(1)} = -10.4167   = -\frac{125}{12} \ ,
\label{Dir25}
\end{equation}
showing excellent agreement. This provides an extremely stringent consistency check on all 
the various methods and results involved in our determination of the
diamagnetic shift in the hydrogen and antihydrogen atoms.

\section{\label{sec: z} The Diamagnetic Shift in Charged Hydrogen-like Ions}

It is of interest to extend these calculations to the case of charged hydrogen-like ions
with $Z > 1$.  These systems are of fundamental interest in the theory of bound-state quantum
electrodynamics and provide, for example, the most precise determination of the electron mass.

In this case, we start from the Hamiltonian
\begin{equation}
    H_{0,Z} = \frac{1}{2m_e} \big(\vec{p}_e + \frac{e}{2} \vec{B}\times \vec{r}_e\,\big)^2 
    + \frac{1}{2m_N} \big(\vec{p}_N - \frac{Z e}{2} \vec{B}\times \vec{r}_N\,\big)^2  - \frac{Z\alpha}{r} 
    \label{GZ1}
\end{equation}
where $m_N$ is the nuclear mass. 
We will retain recoil corrections as in Section \ref{sec: Graham Non-Rel}, but neglect finite nuclear
size corrections at this point.

\subsection{\label{Zrecoil} Recoil effects for $Z > 1$}

We define CM coordinates and the corresponding conjugate momenta $\vec{p}$, $\vec{P}$ as before.
The construction of the momenta $\vec{k}$, $\vec{K}$, however, now depends on the nuclear
charge $Z$, giving
\begin{align}
    \vec{k} &= \vec{p} + \eta_Z \, \frac{e}{2}  \vec{B} \times \vec{R}\ ,  \nonumber \\
    \vec{K} &= \vec{P} -\eta_Z \,\frac{e}{2}  \vec{B} \times \vec{r}  
    + (Z-1) \frac{e}{2}  \vec{B} \times \vec{R}\ ,
    \label{GZ2}
\end{align}
with the corresponding Hamiltonian
\begin{align}
    H_{0,Z} = &~\frac{1}{2\mu} \big( \vec{k} + \lambda_Z\, \frac{e}{2} \vec{B}\times \vec{r}\, \big)^2 \nonumber \\
    &+\frac{1}{2M} \big( \vec{K} + \eta_Z\, e \vec{B}\times \vec{r} - (Z-1) e \vec{B}\times \vec{R}\,\big)^2 \ .
    \label{GZ3}
\end{align}
Here,
\begin{equation}
    \lambda_Z = \frac{(m_N^2 - Z m_e^2)}{M^2}\ , ~~~~~~~~
    \eta_Z = \frac{(m_N + Z m_e)}{M} \ .
    \label{GZ4}
\end{equation}

By construction, the momenta satisfy the required commutation relations as in 
section \ref{sec: Graham Non-Rel}, but while $\vec{K}$ is conserved as before, its components 
do not commute for $Z > 1$,
\begin{equation}
    [K_i, K_j] = -i (Z-1) \epsilon_{ijk} e B_k \ .
    \label{GZ5}
\end{equation}

The principal new feature here is that it is not possible to entirely remove the dependence
on the CM position $\vec{R}$ from the Hamiltonian unless $Z = 1$ \cite{Pachucki}. This is because we are now 
dealing with a \textit{charged} ion in a magnetic field, rather than a neutral atom. 
A useful check is that if we take the limit $\vec{r} \rightarrow 0$ in (\ref{GZ3}), the
Hamiltonian reduces to that of a single charged particle with charge $(Z-1)$ in a magnetic
field $\vec{B}$. Indeed for $\vec{K} = 0$, the Hamiltonian $H = (Z-1)^2 e^2 B^2 R^2 /2M$ describes
a particle moving in a circle of radius $R$ at the cyclotron frequency $\omega_C = (Z-1)eB/M$.

Our interest of course is in the diamagnetic effect which follows from $H_{0,Z}$
written in the form (\ref{GZ3}).
In particular, we need to see whether the recoil effect leading to the identification (\ref{G6}) of
$H_\text{dia}$ still holds for $Z > 1$. From (\ref{GZ3}) we can read off,
\begin{align}
    H_{\text{dia},Z} &= \big( \lambda_Z^2 + \frac{4}{M^2} \eta_Z^2\big) \frac{e^2}{8\mu} (\vec{B}\times\vec{r})^2
    \nonumber \\
    &= \Big[ 1 + 2(Z-1) \frac{ (3 m_N + m_e) m_e^2}{M^3}  \nonumber \\
    &~~~~~~~ + (Z-1)^2 \frac{(4m_N + m_e) m_e^3}{M^4} \Big]
    \frac{e^2}{8\mu} (\vec{B}\times\vec{r})^2  \ .
\label{GZ6}
\end{align}
This exact expression is not especially simple, so to see its content we expand in powers
of $\frac{m_e}{m_N}$. This gives,
\begin{equation}
    H_{\text{dia},Z} = \Big[ 1 + 6 (Z-1) \big(\frac{m_e}{m_N}\big)^2 + \ldots \Big]\, 
    \frac{e^2}{8\mu} (\vec{B}\times\vec{r})^2  \ .
\label{GZ7}
\end{equation}
The key point is that the potential corrections of $O(m_e/m_N)$ to the $Z=1$ result have cancelled,
leaving only a further second-order correction.
We conclude, therefore, that at $O(\frac{m_e}{m_N})$ the diamagnetic Hamiltonian $H_{\text{dia},Z}$ has the
same dependence on the recoil parameter for $Z > 1$ as we found for $Z=1$, though this is not true
at higher order. 

Quantitatively, this gives a shift in the diamagnetic correction for a $2S$ state
of $0.74 (Z-1)/Z^2$ Hz at $B = 1$T.

\subsection{\label{Zrel} Relativistic effects for $Z > 1$}

The immediate difference arising from the Coulomb interaction in (\ref{GZ1}) is
a change in the effective Bohr radius $a_0 \rightarrow a_0/Z$.  The energy levels then acquire the
natural $Z$-dependence,
\begin{equation}
    E_{nS,Z}^{(0)} = - \frac{1}{2 n^2} (Z \alpha)^2 \mu \ .
    \label{GZ8}
\end{equation}

For the diamagnetic term, the $Z$-dependence arises from the expectation value $\langle r^2\rangle$
which is given by the Bohr radius. The generalisation of (\ref{G10}), (\ref{G11}) is then:
\begin{equation}
    E_{\text{dia},nS,Z}^{(0)} = c_{nS}^{(0)} \frac{1}{(Z\alpha)^2} \frac{e^2 B^2}{4 \mu^3} \ ,
    \label{GZ9}
\end{equation}
where $c_{1S}^{(0)} = 1$ and $c_{2S}^{(0)} = 14$. 

For the relativistic corrections, the terms $H_\text{kin}$ and $H_D$ in the Breit Hamiltonian have
no explicit $Z$ dependence, while the exchange interactions $H_{SS}$ and $H_{OO}$, and also $H_{SO}$,
depend on $Z\alpha$.  The remaining $Z$ dependence enters the energy formulae through the modified
Bohr radius.

It is now straightforward to trace the $Z$ dependence through the derivation of the relativistic
corrections to the diamagnetic energy presented in sections \ref{sec: Graham Rel} and \ref{2PT}.
This confirms the natural result that they are of relative order $(Z \alpha)^2$ compared to
$E_{\text{dia},nS,Z}^{(0)}$, and are therefore themselves independent of $Z$.

Collecting the results in (\ref{GDL8}) for $1S$ and (\ref{GR21}), (\ref{GDL9})
for $2S$, together with the state-independent quadratic Zeeman term (\ref{GRQZ}), now shows that for
$Z > 1$ charged ions (neglecting the additional recoil effect in (\ref{GZ7})),
\begin{align}
    E_{\text{dia},1S,Z} &= \frac{1}{(Z\alpha)^2}\,\frac{e^2 B^2}{4\mu^3}\,
    \Big[ 1 - \frac{4}{3} (Z\alpha)^2 + \ldots \Big] \ ,\label {GZ10}\\[6pt]
    E_{\text{dia},2S,Z} &= \frac{1}{(Z\alpha)^2}\,\frac{e^2 B^2}{4\mu^3}\,
    \Big[ 14 - \frac{125}{12}   (Z\alpha)^2 + \ldots \Big]  \ .
    \label{GZ11}
\end{align}

\subsection{Dirac theory at large $Z$ and QED}

The analysis of the diamagnetic shift in the Dirac spinor formalism extends readily
to charged hydrogen-like ions, where we again take the limit $m_N \rightarrow \infty$. 
The Dirac wave functions in Appendix \ref{Appendix A} for the $1S$ and $2S$ states
have the obvious modifications $\alpha\rightarrow Z\alpha$ and $a_0 \rightarrow a_0/Z$,
so $\gamma \rightarrow \sqrt{1-(Z\alpha)^2}$ \textit{etc.}
The Dalgarno-Lewis equations (\ref{Dir18}), (\ref{Dir19}) take the same form with 
the corresponding changes to $E_{1S}$, $E_{2S}$ and with $V = - (Z\alpha)/r$. 

The numerical solutions are found as before and tabulated in Appendix B, Tables \ref{TableA1S}
and \ref{TableA2S}. The values of $c_{nS,Z}^{(1)}$ are extracted from the
formula
\begin{equation}
g_{nS,Z}^{(2|0)} = c_{nS,Z}^{(0)}\, \frac{1}{(Z\alpha)^2} + c_{nS,Z}^{(1)} + c_{nS,Z}^{(2)} (Z\alpha)^2 + \ldots \ ,
\label{GZ12}
\end{equation} 
They agree extremely closely with the relativistic expansion relations 
(\ref{GZ10}), (\ref{GZ11}) for $c_{nS,Z}^{(1)}$,
drifting only slightly as $Z$ becomes large and the higher order terms begin to become appreciable.

Plotting the numerical Dirac calculation for selected values of $Z$ clearly illustrates the
$1/(Z\alpha)^2$ behaviour of the leading term in the analytic formula for 
$g_{nS,Z}^{(2|0)}$ for both $1S$ and $2S$ states. However, to show greater discrimination,
in Fig.~\ref{Fig1} we have plotted the difference $\Delta g_{nS,Z}^{(2|0)}$ from this term,
taken from Tables \ref{TableA1S} and \ref{TableA2S}. This isolates the relativistic corrections.
For both $1S$ and $2S$ this shows the excellent agreement between the relativistic expansion
and all-orders Dirac theory, while the increasing contribution of the higher-order terms
at high $Z$ is also visible. The $1S$ result is extremely well fitted 
with $c_{1S,Z}^{(1)} = -4/3$, $c_{1S,Z}^{(2)} = 0.19$.  The $2S$ result is more sensitive to the extremely
high $Z$ points and here the fit shown in Fig.~\ref{Fig1} includes an even higher term in the
expansion: $c_{2S,Z}^{(1)} = -125/12$, $c_{2S,Z}^{(2)} = -0.035$, $c_{2S,Z}^{(3)} = -0.40$ .

%We have illustrated these results in Figures 1 and 2. In Fig.~\ref{Fig1a} and \ref{Fig1b}
%we have plotted the analytic formula for $g_{nS,Z}^{(2|0)}$ for $1S$ and $2S$ states together with
%the numerical Dirac calculation for selected values of $Z$. On this scale, the agreement simply reflects
%the $1/(Z\alpha)^2$ behaviour of the leading term. The difference $\Delta g_{nS,Z}^{(2|0)}$ from this term,
%taken from Tables \ref{TableA1S} and \ref{TableA2S}, is therefore
%plotted in Figs.~\ref{Fig2a} and \ref{Fig2b}, which isolates the relativistic corrections. 
%For both $1S$ and $2S$ this shows the excellent agreement between the relativistic expansion
%and all-orders Dirac theory, while the increasing contribution of the higher-order terms
%at high $Z$ is also visible. The $1S$ result is extremely well fitted 
%with $c_{1S,Z}^{(1)} = -4/3$, $c_{2S,Z}^{(2)} = 0.19$.  The $2S$ result is more sensitive to the extremely
%high $Z$ points and here the fit shown in Fig.~\ref{Fig2b} includes an even higher term in the
%expansion: $c_{1S,Z}^{(1)} = -125/12$, $c_{2S,Z}^{(2)} = -0.035$, $c_{2S,Z}^{(3)} = -0.40$ .

A different approach to finding the diamagnetic and quadratic Zeeman shifts for highly charged
ions with $Z$ in the range 14 - 92 is described in \cite{russians}.
They start with the 2nd order perturbation formula (\ref{Dir9}) and evaluate the sum over states
directly (still with $m_N\rightarrow \infty$). Their results for $g_{nS,Z}^{(2|0)}$
(taken from Table 1 in \cite{russians}) are included here in Tables \ref{TableA1S} and \ref{TableA2S} 
for comparison. For the values they quote, the agreement between the Dalgarno-Lewis approach
and the sum over states method is excellent, especially in the smaller $Z$ range.
This agreement demonstrates the value of the simpler and numerically efficient Dalgarno-Lewis
method even when a simple analytic solution for the perturbed wave function is not possible.

The main purpose of \cite{russians} was however to calculate the 1-loop self-energy and vacuum
polarisation corrections, defined as above with coefficient $g_{nS,Z}^{(2|1)}$.  
%We have plotted
%$g_{1s,Z}^{(2|1)}$ and $g_{2S,Z}^{(2|1)}$, from Table V of \cite{russians} in Fig3. 
For the $2S$ states,
their numerical methods begin to break down for $Z\lesssim 20$ with very large errors on the values
of $g_{2S,Z}^{(2|1)}$ for those values.
%, as is evident in the plot. 
Nevertheless, even a rough extrapolation suggests strongly
that the 1-loop corrections to the diamagnetic shift for hydrogen with $Z=1$ 
should not exceed 1 Hz, in line with the expected further $O(\alpha)$ suppression from the loop
diagrams and still below current experimental precision.

\section{Conclusions}
\label{sec: conclusions}

In summary, we have conducted a comprehensive investigation of relativistic corrections to the 
diamagnetic effect in hydrogen and highly charged hydrogen-like ions. 
In magnetic fields of around 1 \text{T}, characteristic of the ALPHA trap, the total
relativistic correction to the $1S$--$2S$ transition frequency of -14.4 \text{Hz} is commensurate
with the current uncertainty of measurements in hydrogen.
The shift must therefore be considered in future more precise comparisons between 
the $1S$--$2S$ transition frequencies in hydrogen and antihydrogen when interpreted as a test of CPT invariance. 
We have considered higher order corrections and find that they will be insignificant unless the
precision in both hydrogen and antihydrogen experiments improves beyond current state-of-the-art. 
We have approached the problem both by a relativistic expansion in $O(\alpha^2)$ using the Breit
Hamiltonian and directly in the Dirac 4-spinor formalism, which captures terms of all orders in 
$\alpha$ in tree-level QED. In both cases, perturbation theory was resolved using the Dalgarno-Lewis
method.
We have also applied the formalism to highly charged hydrogen-like ions and find excellent 
agreement between our work and a previous numerical study provided that the quadratic Zeeman effect 
is included. 
This work can further be extended to future spectroscopy of antihydrogen molecular ions in 
Penning traps \cite{SchillerUlmer}. 

%\vskip1cm

\section{Acknowledgements}

H.L.M and F.R. were supported by the U.S. National Science Foundation under Grant No.~2409162-PHY. 
S.E.~acknowledges support from EPSRC with Project References EP/T019239/1 and UKRI2040.
G.M.S.~acknowledges hospitality at TH Division, CERN as a Visiting Scientist.
Early stages of this work were greatly assisted by insight from Gordon Drake at the
University of Windsor and the work in \cite{Thesis}.
Claude AI was used in the development of Section \ref{sec: Dirac} and Appendix \ref{Appendix A} and 
in the numerical results in Tables \ref{TableA1S} and \ref{TableA2S}.

\bibliography{citations}% Produces the bibliography via BibTeX.

\appendix{
\section{Dirac wave functions and the $O(\alpha^2)$ diamagnetic shift\label{Appendix A}}

The explicit solutions for the Dirac wave functions in the $1S$ and $2S$ states are,
first for $1S$:
\begin{align}
g_{1,-1}(r) &=  N_1 \sqrt{1 + \gamma} \,\Big(\frac{2r}{a_0}\Big)^{\gamma-1}\, e^{-r/a_0}
\nonumber \\[4pt]
f_{1,-1}(r) &= -N_1 \sqrt{1-\gamma}\, \Big(\frac{2r}{a_0}\Big)^{\gamma-1}\, e^{-r/a_0} \ ,
\label{A1}
\end{align}
with
\begin{equation}
\gamma = \sqrt{1 -\alpha^2} \ , ~~~E_{1S} = \gamma m_e \ , 
~~~N_1 = \frac{2}{\sqrt{\Gamma(1+2\gamma)}}\frac{1}{a_0^{3/2}} \ ,
\label{A2}
\end{equation}
and for $2S_{1/2}$:
\begin{align}
g_{1,-1}(r) &= N_2 \sqrt{\frac{n^* + 1 + \gamma}{n^*}} \,
\Big[n^* - \Big(\frac{n^* + 1}{1+2\gamma}\Big) \frac{2r}{n^* a_0}\Big]  \nonumber \\[4pt]
&~~~~\times \Big(\frac{2r}{n^* a_0}\Big)^{\gamma - 1} e^{-r/n^* a_0} \ ,\nonumber \\[6pt]
f_{1,-1}(r) &= -N_2 \sqrt{\frac{n^* - 1 - \gamma}{n^*}} \,
\Big[n^* + 2  - \Big(\frac{n^* + 1}{1+2\gamma}\Big) \frac{2r}{n^* a_0}\Big] \nonumber \\[4pt]
&~~~~\times \Big(\frac{2r}{n^* a_0}\Big)^{\gamma - 1} e^{-r/n^* a_0} \ , 
\label{A3}
\end{align}
with
\begin{align}
n^* &= \sqrt{2(1+\gamma)}\ , ~~~E_{2S} = \frac{1}{n^*}(1+\gamma) m_e \ , ~~~ \nonumber \\[4pt]
N_2 &= \sqrt{\frac{n^* - 1}{4n^* \Gamma(1 + 2\gamma)}} \Big(\frac{2}{n^* a_0}\Big)^{3/2} \ .
\label{A4}
\end{align}
These forms are used in full in the numerical solutions presented in the text.

To find the $O(\alpha^2)$ relativistic corrections to the diamagnetic shift analytically using the
Dalgarno-Lewis equations ({\ref{Dir18}), (\ref{Dir19}), the first step is to expand these solutions 
in powers of $\alpha$. Keeping the Bohr radius fixed, and defining the dimensionless variable
$\rho = r/\alpha$, this gives for the $1S$ state,
\begin{align}
g(\rho) &= \frac{1}{a_0^{3/2}} \Big[ 2 e^{-\rho} + \alpha^2 e^{-\rho}\big(\frac{5}{4} -L(\rho)\big) + \ldots \Big]
\nonumber \\
f(\rho) &= \frac{1}{a_0^{3/2}} \Big[ - \alpha e^{-\rho} - \frac{1}{2}\alpha^3 e^{-\rho} \big(\frac{7}{4} - L(\rho)\big)
+ \ldots \Big]
\label{A5}
\end{align}
with $L(\rho) = \log(2\rho) + \gamma_E$. Notice that the `small' component of the Dirac 4-spinor (\ref{Dir1})
is suppressed by $O(\alpha)$. 

To solve the Dalagarno-Lewis equations, we make the ansatz
\begin{align}
\delta g_S(\rho) &=  \frac{eB}{2m_e} \frac{1}{a_0^{1/2}} e^{-\rho} \Big[ \frac{1}{\alpha}\, \delta g_S^{(-1)}
+ \alpha \,\delta g_S^{(1)} + \ldots \Big]  \ , \nonumber \\
\delta f_S(\rho) &=  \frac{eB}{2m_e} \frac{1}{a_0^{1/2}} e^{-\rho} \Big[  \delta f_S^{(0)}
+ \alpha^2 \,\delta f_S^{(2)}  + \ldots \Big]
\label{A6}
\end{align}
Focusing first on the $S_{1/2}$ channel (\ref{Dir18}), and equating coefficients of powers of $\alpha$
from $O(1/\alpha)$ to $O(\alpha^2)$, gives
\begin{align}
&\delta g_S^{(-1)\,\prime} - \delta g_S^{(-1)}  - 2 \,\delta f_S^{(0)}   =   \frac{4}{3} \rho \ , \nonumber \\[4pt]
&\delta f_S^{(0)\,\prime}  - \frac{1}{2}\big(1 - \frac{2}{\rho}\big)\, \Big( 2\,\delta f_S^{(0)} + \delta g_S^{(-1)}\Big)
= -2 + \frac{2}{3}\rho \ , \nonumber \\[4pt]
&\delta g_S^{(1)\,\prime} -  \Big(\delta g_S^{(1)}+ 2\, \delta f_S^{(2)}\Big) + 
\frac{1}{2}\big(1 - \frac{2}{\rho}\big)\, \delta f_S^{(0)} \nonumber \\
&~~~~~~~~~~~~~~~~~~~~~~~~~~~~~~= -1  + \frac{2}{3}\rho\, \big(\frac{5}{4} - L\big) \ ,
\nonumber \\[4pt]
&\delta f_S^{(2)\,\prime}  - \frac{1}{2}\big(1 -\frac{2}{\rho}\big)\, \Big(2\, \delta f_S^{(2)} + \delta g_S^{(1)}\Big)
\nonumber \\ 
&~~~~~~~~~~~~~~~~~~~~~~~~~~~~~~= \frac{1}{3} \rho \,\big(\frac{7}{4} - L\big) - \frac{1}{4}\big(\frac{5}{4} - L\big) 
+\frac{2}{3} \ .\nonumber\\[4pt]
\label{A7}
\end{align}

The first two are solved by
\begin{equation}
\delta g_S^{(-1)} = 0\ , ~~~~~~\delta f_{S}^{(0)} =- \frac{2}{3}\rho\ .
\label{A8}
\end{equation}
This is already sufficient to give the leading diamagnetic shift from this channel (see (\ref{Dir21})),
\begin{align}
E_{\text{dia},1S}^{\,S_{1/2}} \Big|_{O(1)}  &= -\frac{eB}{2} a_0^4 \int_0^\infty d\rho\, \rho^3 
\frac{2}{3} \Big( f_{1S}\,\delta g_S + g_{1S}\,\delta f_S\Big) \Big|_{O(1)} \nonumber \\[6pt]
&= -\frac{2}{3}\,\frac{e^2 B^2}{4 m_e}\, a_0^{7/2} \, \int_0^\infty d\rho\,\rho^3 e^{-\rho}\, 
g_{1S}^{(0)}\, \delta f_S^{(0)}  \nonumber \\[6pt]
&= \frac{2}{3} \,\frac{e^2 B^2}{4 m_e}\,a_0^2 \ .
\label{A9}
\end{align}

The relativistic correction follows from the second two equations in (\ref{A7}). 
Solving these and imposing the orthogonality condition on the perturbed Dirac wave function,
that is
\begin{equation}
\int_0^\infty d\rho\,\rho^2\,\big(g_{1S}\, \delta g_S + f_{1S} \,\delta f_S \big) = 0 \ ,
\label{A10}
\end{equation}
gives,
\begin{equation}
\delta g_S^{(1)} = \frac{1}{3} (6 - 5\rho) \ ,~~~~~~
\delta f_S^{(2)} = -1 + \frac{1}{4}\rho + \frac{1}{3}\rho \,L \ .
\label{A11}
\end{equation}
The contribution to $E_{\text{dia},1S}$ is then
\begin{align}
E_{\text{dia},1S}^{\,S_{1/2}} \Big|_{O(\alpha^2)} &= - \frac{2}{3}\,\frac{e^2 B^2}{4 m_e} a_0^{7/2} 
\,\int_0^\infty d\rho\, \rho^3 \, \nonumber \\[4pt]
&~~~~\times \Big( f_{1S}^{(1)}\,\delta g_S^{(1)} \,+\, g_{1S}^{(0)}\,\delta f_S^{(2)} \,+\, 
g_{1S}^{(2)}\, \delta f_S^{(0)} \Big)  \nonumber \\[6pt]
&= - \big(\frac{19}{18} \,\alpha^2 \big)\,\frac{e^2 B^2}{4 m_e}\,a_0^2  \ .
\label{A12}
\end{align}

The contributions from the $D_{3/2}$ channel follow in the same way.
The Dalgarno-Lewis equations (\ref{Dir19}) separate into powers of $\alpha$ as before giving,
\begin{align}
&\delta g_D^{(-1)\,\prime} - \big(1 - \frac{3}{\rho}\big)\,\delta g_D^{(-1)}  - 2 \,\delta f_D^{(0)}   
=   \frac{2 \sqrt{2}}{3} \rho \ , \nonumber \\[4pt]
&\delta f_D^{(0)\,\prime}  - \big(1 + \frac{1}{\rho}\big)\, \delta f_D^{(0)} 
- \frac{1}{2} \big(1 - \frac{2}{\rho}\big)\,\delta g_D^{(-1)}
= \frac{\sqrt{2}}{3}\rho \ , \nonumber \\[4pt]
&\delta g_D^{(1)\,\prime} -  \big(1 - \frac{3}{\rho}\big)\,\delta g_D^{(1)}  
+ \frac{1}{2}\big(1 - \frac{2}{\rho}\big)\, \delta f_D^{(0)} - 2\,\delta f_D^{(2)} \nonumber \\
&~~~~~~~~~~~~~~~~~~~~~~~~~~~~~~~~~~~~~~~~~~~~~=  \frac{\sqrt{2}}{3} \, \rho\, \big(\frac{5}{4} - L\big) \ ,
\nonumber \\[4pt]
&\delta f_D^{(2)\,\prime}  - \big(1 +\frac{1}{\rho}\big)\, \delta f_D^{(2)} 
- \frac{1}{2}\big(1 - \frac{2}{\rho}\big)\, \delta g_D^{(1)}
\nonumber \\ 
&~~~~~~~~~~~~~~~~~~~~~~~~~~~~~~~~~~~~~~~~~~~~~= \frac{\sqrt{2}}{6}\, \rho \,\big(\frac{7}{4} - L\big) \ ,
\nonumber\\[4pt]
\label{A13}
\end{align}
with solutions
\begin{equation}
\delta g_D^{(-1)} = 0 \ , ~~~~~~~~\delta f_D^{(0)} = - \frac{\sqrt{2}}{3}\,\rho \ ,
\label{A14}
\end{equation}
and
\begin{align}
&\delta g_D^{(1)} = \frac{\sqrt{2}}{36 \rho^3}\, \Big[\rho\,(17\rho^2 + 36 \rho + 36) \nonumber \\[4pt]
&~~~~~~~-\,3\,(2\rho^3 + \rho^2 + 9\rho +6) L \,+\, 9(\rho - 2)\, e^{2\rho}\,E_1(2\rho) \Big] \ , \nonumber \\
&\delta f_D^{(2)} = \frac{\sqrt{2}}{72\rho^3}\, \Big[\rho\,(-21\rho^3 - 5\rho^2 + 9\rho + 18) \nonumber \\[4pt]
&~~~~~~~+ (12\rho^4 + 6 \rho^3 - 9\rho - 9) L \,+\, 9(\rho -1)\,e^{2\rho}\,E_1(2\rho) \Big] \ . \nonumber\\[4pt]
\label{A15}
\end{align}
The latter two are significantly more complicated but are still elementary, involving only the
single special function $E_1(2\rho)$.

The first two wave functions in (\ref{A14}) give the leading contribution to $E_{\text{dia},1S}$,
\begin{align}
E_{\text{dia},1S}^{\,D_{3/2}}\Big|_{O(1)} &= - \frac{\sqrt{2}}{3}\frac{e^2 B^2}{4 m_e}\,a_0^{7/2}\,
\int_0^\infty d\rho\,\rho^3 \, g_{1S}^{(0)} \,\delta f_D^{(0)} \nonumber \\[6pt]
&= \frac{1}{3}\,\frac{e^2 B^2}{4 m_e}\,a_0^2 \ ,
\label{A16}
\end{align}
while the solutions in (\ref{A15}) give the relativistic correction,
\begin{align}
E_{\text{dia},1S}^{\,D_{3/2}} \Big|_{O(\alpha^2)} &= - \frac{\sqrt{2}}{3}\,\frac{e^2 B^2}{4 m_e} a_0^{7/2} 
\,\int_0^\infty d\rho\, \rho^3 \, \nonumber \\[4pt]
&~~~~\times \Big( f_{1S}^{(1)}\,\delta g_D^{(1)} \,+\, g_{1S}^{(0)}\,\delta f_D^{(2)} \,+\, 
g_{1S}^{(2)}\, \delta f_D^{(0)} \Big)  \nonumber \\[6pt]
&= - \big(\frac{5}{18} \,\alpha^2 \big)\,\frac{e^2 B^2}{4 m_e}\,a_0^2  \ .
\label{A17}
\end{align}

Finally, assembling the results for the $S_{1/2}$ and $D_{3/2}$ channels gives
\begin{align}
E_{\text{dia},1S} &= \frac{e^2 B^2}{4 m_e}\,a_0^2 \,\Big[\, \big(\frac{2}{3} +\frac{1}{3}\big) 
\,-\, \big(\frac{19}{18} + \frac{5}{18}\big) \,\alpha^2 \,+\,\ldots \Big] \nonumber \\[6pt]
&= \frac{1}{\alpha^2}\,\frac{e^2 B^2}{4 m_e^3}\, \Big[\, 1 \,-\, \frac{4}{3}\,\alpha^2 \,+\,\ldots \Big] \ .
\label{A18}
\end{align}
Both the total result and its decomposition into channels agree with the numerical result quoted
in section \ref{sec: Dirac}, Table \ref{Table DDL}, and with the result found with the 
Breit Hamiltonian including the quadratic Zeeman contribution.

A similar analysis can be carried through for the $2S$ state. We will not quote the forms of the
Dalgarno-Lewis wave functions here but simply quote the final result for the diamagnetic shift,
together with its decomposition into $S_{1/2}$ and $D_{3/2}$ channels:
\begin{align}
E_{\text{dia},2S} &= \frac{e^2 B^2}{4 m_e}\,a_0^2 \,\Big[\, \big(\frac{28}{3} +\frac{14}{3}\big) 
\,-\, \big(\frac{64}{3} + \frac{119}{36}\big) \,\alpha^2 \,+\,\ldots \Big] \nonumber \\[6pt]
&= \frac{1}{\alpha^2}\,\frac{e^2 B^2}{4 m_e^3}\, \Big[\, 14 \,-\, \frac{125}{12}\,\alpha^2 \,+\,\ldots \Big] 
\ ,
\label{A19}
\end{align}
which is again in agreement with our earlier results.  This demonstrates clearly how the conventional
Dalgarno-Lewis method can be extended to the Dirac 4-spinor formalism, allowing analytic results
to be obtained in perturbation theory in a systematic relativistic expansion.

\vskip1.5cm

\section{Diamagnetic shifts for $Z >1$ \label{AppendixB}}

We present here in, Tables \ref{TableA1S} and \ref{TableA2S}, the full numerical results 
for the diamagnetic shift coefficients $g_{nS,Z}^{(2|0)}$
for a range of values of $Z$ for the charged hydrogen-like ions discussed in section \ref{sec: z}.
The total value is quoted along with the individual contributions from the $S_{1/2}$ and $D_{3/2}$
channels in the Dalgarno-Lewis calculation.  The quantity $\Delta g_{nS,Z}^{(2|0)}$ shown here is simply
the difference between the calculated values of $g_{nS,Z}^{(2|0)}$ and the leading order result
$c_{nS,Z}^{(0)} / (Z\alpha)^2$. The variation from the constant values $c_{1S,Z}^{(1)} = -4/3$ and 
$c_{2S,Z}^{(1)}= -125/12$ quoted in (\ref{GZ10}), (\ref{GZ11}) is ascribed to the increasing sensitivity to the 
higher order relativistic corrections of $O(Z\alpha)^2$ for higher values of $Z$. 

\onecolumngrid
\vskip1cm

\begin{table*}[h]
\centering
\begin{tabular}{|c|c|c|c|c|c|c|}
\hline
$Z$ & $Z\alpha$ & $S_{1/2}$ channel & $D_{3/2}$ channel & Total $g^{(2|0)}_{1S,Z}$ & $\Delta g_{1S,Z}^{(2|0)}$ & Ref.\cite{russians}\\[2pt]
\hline
{}&{}&{}&{}&{}&{}&{}\\
1  & 0.0072974 & 12518.18783 & 6259.34391 & 18777.53175 & $-1.33332$ &  -- \\[2pt]
2  & 0.0145947 & 3128.75533  & 1564.62765 & 4693.38298  & $-1.33329$ &  -- \\[2pt]
4  & 0.0291894 & 781.39731   & 390.94859  & 1172.34590  & $-1.33317$ &  -- \\[2pt]
10 & 0.0729735 & 124.13784   & 62.31849   & 186.45633   & $-1.33232$ &  -- \\[2pt]
14 & 0.1021629 & 62.82002    & 31.65917   & 94.47919    & $-1.33134$ &  94.47936 \\[2pt]
16 & 0.1167576 & 47.85021    & 24.17400   & 72.02421    & $-1.33073$ &  72.02440 \\[2pt]
18 & 0.1313524 & 37.58721    & 19.04221   & 56.62942    & $-1.33004$ &  56.62964 \\[2pt]
20 & 0.1459471 & 30.24642    & 15.37148   & 45.61790    & $-1.32927$ &  45.61813 \\[2pt]
24 & 0.1751365 & 20.68481    & 10.58992   & 31.27473    & $-1.32747$ &  31.27499 \\[2pt]
32 & 0.2335153 & 11.18022    & 5.83566    & 17.01588    & $-1.32286$ &  17.01625 \\[2pt]
54 & 0.3940570 & 3.26667     & 1.87029    & 5.13696     & $-1.30298$ &   5.13783 \\[2pt]
82 & 0.5983829 & 0.87628     & 0.65600    & 1.53228     & $-1.26053$ &   1.53519 \\[2pt]
92 & 0.6713564 & 0.51383     & 0.46502    & 0.97885     & $-1.23982$ &   0.98376 \\[2pt]
\hline 
\end{tabular}
\caption{The values of $g^{(2|0)}_{1S,Z}$ determined using the Dalgarno-Lewis method in Dirac
theory, showing the individual contributions of the $S_{1/2}$ and $D_{3/2}$ channels,
togther with the difference $\Delta g_{1S,Z}^{(2|0)}$ from the leading order term, which determines 
the relativistic corrections. The corresponding
results from \cite{russians} are shown for comparison.
\label{TableA1S}}
\end{table*}

\begin{table*}[h]
\centering
\begin{tabular}{|c|c|c|c|c|c|c|}
\hline
$Z$ & $Z\alpha$ & $S_{1/2}$ channel & $D_{3/2}$ channel & Total $g^{(2|0)}_{2S,Z}$ & $\Delta g_{2S,Z}^{(2|0)}$ & Ref.\cite{russians}\\[2pt]
\hline
{}&{}&{}&{}&{}&{}&{}\\
1  & 0.0072974 & 175262.29621 & 87631.39811 & 262893.69432 & $-10.41667$ & -- \\[2pt]
2  & 0.0145947 & 43810.24072  & 21905.37035 &  65715.61107  & $-10.41667$ & -- \\[2pt]
4  & 0.0291894 & 10947.22684  & 5473.86340  &  16421.09024  & $-10.41670$ & -- \\[2pt]
10 & 0.0729735 & 1745.58292   & 873.04133   &   2618.62426   & $-10.41685$ & -- \\[2pt]
14 & 0.1021629 & 887.12047    & 443.80999   &   1330.93046   & $-10.41705$ & 1330.93000 \\[2pt]
16 & 0.1167576 & 677.53489    & 339.01712   &   1016.55201   & $-10.41718$ & 1016.55000 \\[2pt]
18 & 0.1313524 & 533.84368    & 267.17143   &    801.01511    & $-10.41733$ &  801.02000 \\[2pt]
20 & 0.1459471 & 431.06219    & 215.78059   &    646.84277    & $-10.41750$ &  646.84400 \\[2pt]
24 & 0.1751365 & 297.17569    & 148.83712   &    446.01281    & $-10.41794$ &  446.01500 \\[2pt]
32 & 0.2335153 & 164.04955    & 82.27347    &    246.32303    & $-10.41927$ &  246.32590 \\[2pt]
54 & 0.3940570 & 52.98964     & 26.74101    &     79.73065     & $-10.42851$ &   79.73767 \\[2pt]
82 & 0.5983829 & 18.92529     & 9.70332     &     28.62860     & $-10.47076$ &   28.65524 \\[2pt]
92 & 0.6713564 & 13.54551     & 7.01064     &     20.55615     & $-10.50530$ &   20.60414 \\[2pt]
\hline
\end{tabular}
\caption{As Table \ref{TableA1S} for $g^{(2|0)}_{2S,Z}$ and $\Delta g_{2S,Z}^{(2|0)}$.
\label{TableA2S}}
\end{table*}

%\twocolumngrid

\begin{figure}[h]
\centering{ {\includegraphics[scale=0.65]{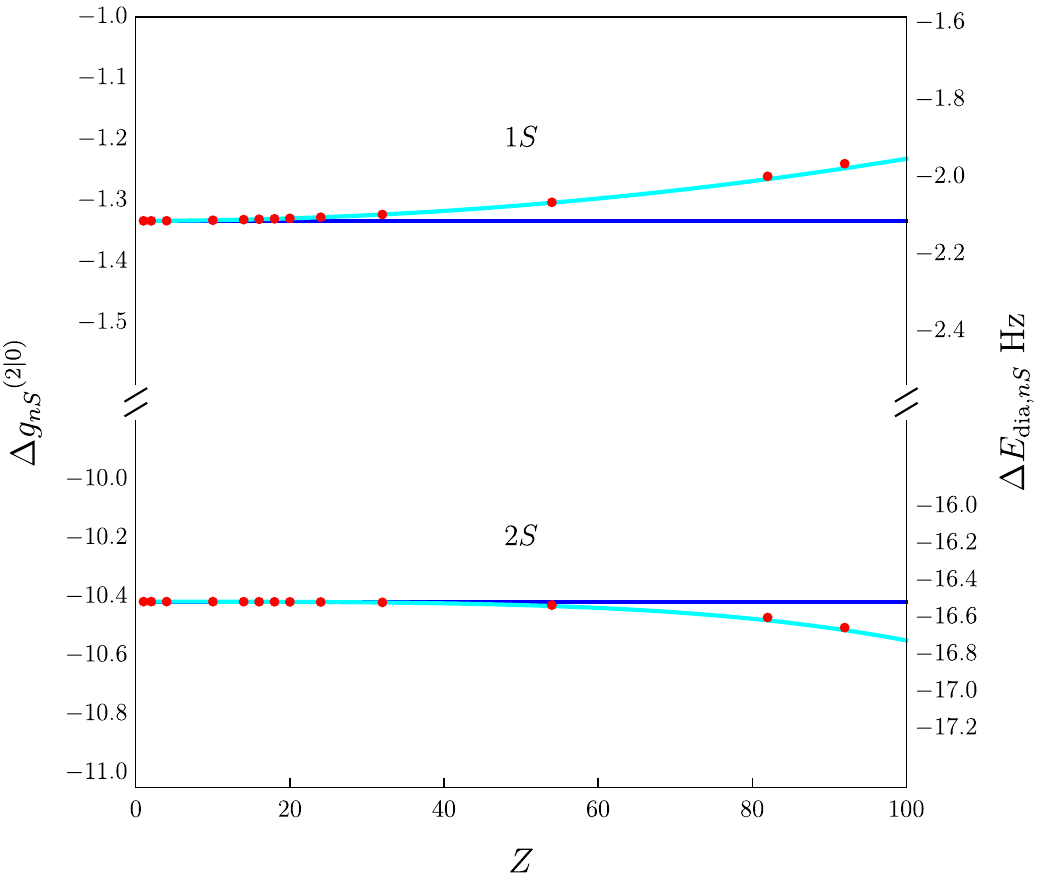} } } 
\caption{The red points show the total relativistic correction  $\Delta g_{nS,Z}^{(2|0)}$ given
by the difference of $g_{nS,Z}^{(2|0)}$ from the corresponding leading order term, as tabulated
in Tables \ref{TableA1S} and \ref{TableA2S}. The blue lines show the contributions 
$c_{1S,Z}^{(1)} = -4/3$ and $c_{2S,Z}^{(2)} = -125/12$ calculated analytically in the relativistic expansion.
The cyan curves show a fit including higher-order corrections of $0.19 (Z\alpha)^2$ for $1S$
and $-0.035(Z\alpha)^2 -0.40(Z\alpha)^4$ for $2S$, which 
contribute significantly only at higher values of $Z$.
The right-hand scale shows the equivalent values of $\Delta E_{\text{dia},nS} = \Delta g_{nS}^{(2|0)}\,
e^2 B^2 / 4 m_e^3$, as defined in (\ref{Dir22}), at $B= 1\text{T}$.
}
\label{Fig1}
\end{figure}

\end{document}